\documentclass[pdflatex,Numbered]{sn-jnl}
\usepackage[numbers,sort&compress]{natbib}

\usepackage{amsmath,amssymb,amsfonts,mathtools,bm}
\usepackage{graphicx}
\usepackage{booktabs,tabularx,array,multirow}
\usepackage{adjustbox}
\usepackage{float}
\usepackage[ruled,vlined]{algorithm2e}
\usepackage{xcolor}
\usepackage{listings}
\usepackage{xspace}
\usepackage{textcomp}
\usepackage{manyfoot}
\usepackage[nameinlink,capitalise]{cleveref}

\let\table\tableorg
\let\endtable\endtableorg

\setcitestyle{numbers,square,comma}
\crefname{figure}{Fig.}{Figs.}
\Crefname{figure}{Fig.}{Figs.}
\crefname{equation}{Eq.}{Eqs.}
\Crefname{equation}{Equation}{Equations}
\crefname{algocf}{Algorithm}{Algorithms}
\Crefname{algocf}{Algorithm}{Algorithms}
\graphicspath{{figures/}}
\definecolor{linkred}{HTML}{7B1712}
\hypersetup{
  colorlinks=true,
  linkcolor=linkred,
  citecolor=linkred,
  urlcolor=linkred,
  pdftitle={CREDO-AI: A Regime-Aware Framework for Qualified Engineering Equation Discovery and Active Model Discrimination},
  pdfauthor={Parisa Tayerani, Serena L. Green, Mahmood Mousavi}
}

\newcolumntype{Y}{>{\raggedright\arraybackslash}X}
\newcolumntype{C}[1]{>{\centering\arraybackslash}p{#1}}

\newcommand{\D}{\mathcal{D}}
\newcommand{\X}{\mathcal{X}}
\newcommand{\E}{\mathcal{E}}
\newcommand{\Eadm}{\mathcal{E}_{\mathrm{adm}}}
\newcommand{\C}{\mathcal{C}}
\newcommand{\F}{\mathcal{F}}
\newcommand{\Pcal}{\mathcal{P}}
\newcommand{\R}{\mathbb{R}}
\newcommand{\EP}{\mathsf{EP}}
\newcommand{\Credo}{\textsc{CREDO-AI}\xspace}
\newcommand{\Kcal}{\mathcal{K}}
\newcommand{\Ucal}{\mathcal{U}}
\newcommand{\ind}{\mathbb{I}}
\newcommand{\MI}{\mathrm{I}}
\newcommand{\RMSE}{\mathrm{RMSE}}
\newcommand{\BIC}{\mathrm{BIC}}
\newcommand{\RSS}{\mathrm{RSS}}
\newcommand{\MAPE}{\mathrm{MAPE}}
\newcommand{\Rey}{\mathit{Re}}
\newcommand{\Fn}{\mathit{Fn}}
\newcommand{\OOD}{\mathrm{OOD}}
\newcommand{\status}[1]{\texttt{#1}}

\DeclareMathOperator*{\argmax}{arg\,max}
\DeclareMathOperator*{\argmin}{arg\,min}
\DeclareMathOperator{\Var}{Var}
\DeclareMathOperator{\complexity}{Comp}
\SetAlFnt{\small}
\DontPrintSemicolon

\lstdefinestyle{jsonstyle}{
  basicstyle=\ttfamily\scriptsize,
  numbers=none,
  showstringspaces=false,
  breaklines=true,
  breakatwhitespace=false,
  frame=single,
  rulecolor=\color{black!25},
  columns=fullflexible,
  keepspaces=true,
  tabsize=2
}

\begin{document}

\title[CREDO-AI: regime-aware qualified equation discovery]{\Credo: A Regime-Aware Framework for Qualified Engineering Equation Discovery and Active Model Discrimination}
\author[1]{\fnm{Parisa} \sur{Tayerani}}
\author[1]{\fnm{Serena L.} \sur{Green}}

\author*[1]{\fnm{Mahmood} \sur{Mousavi}}\email{mousavs1@erau.edu}

\affil*[1]{\orgdiv{School of Engineering}, \orgname{Embry-Riddle Aeronautical University}, \orgaddress{\city{Daytona Beach}, \state{FL} \postcode{32114}, \country{USA}}}

\abstract{\unboldmath Symbolic regression recovers compact expressions from data, yet an expression becomes an engineering equation only when its operating regime, validity limits, and supporting evidence are stated explicitly. This paper introduces \Credo, a closed-loop framework that treats law identification, regime inference, qualification, verification, and model discrimination as one inference problem. Its central artifact is the Equation Passport, a versioned record that binds a candidate law to its physical types, regime map, qualified domain, calibrated uncertainty, property checks, provenance, and next discriminating experiment. A reproducible demonstrator of a restricted subset is evaluated on synthetic benchmarks and four experimental datasets from pipe flow, ship hydrodynamics, and laser powder-bed fusion, and against seven baselines that include three symbolic-regression systems. Utilizing Nikuradse's 362 rough-pipe measurements, the framework identifies four regimes, recovers the fully rough plateau as 1.726 against the classical $1.74$, and predicts the friction factor of an unseen pipe within 1.18\%, on par with the strongest baselines. Leveraging smooth-pipe data, the framework locates the laminar--turbulent transition at a Reynolds number of 2885, recovers $f\Rey=64.7$ against the exact $64$, and gives the lowest extrapolation error. Synthetic two-regime laws indicate its out-of-domain error is lower by a factor of 3.2 to 4.8 relative to the best baseline. Where no sharp regime exists, as for yacht resistance and compiled melt-pool depths, it matches the baselines without improving on them, and conformal coverage falls from the nominal $90\%$ to 85.5\% for unseen pipes. These boundaries motivate a prospective additive-manufacturing protocol for application-specific validation.

\par\vspace{8pt}\noindent\begin{minipage}{\dimexpr\linewidth-48pt\relax}\fontsize{9bp}{11bp}\selectfont
\textbf{Article Highlights}
\renewcommand{\labelitemi}{$\bullet$}%
\begin{itemize}\setlength{\itemsep}{0pt}\setlength{\parskip}{0pt}
\item Each discovered equation carries a record of where it applies, how certain it is, and what evidence supports it.
\item Tests on four experimental datasets show clear gains when a system has sharp physical regimes, and parity otherwise.
\item The study also reports where the approach does not help, such as uncertainty intervals that fail for unseen specimens.
\end{itemize}
\end{minipage}}


\maketitle

\section{Introduction}
\label{sec:introduction}

Engineering practice compresses observations, mechanisms, and design experience into equations that can be inspected, differentiated, and embedded in simulation. Constitutive laws, transport correlations, fatigue relations, and closure models allow engineers to reason across operating conditions and to carry knowledge into optimization and qualification workflows. Symbolic regression, which searches a space of mathematical expressions rather than fitting one prescribed functional form, has made the automated recovery of such relations increasingly plausible \citep{koza1992genetic,schmidt2009distilling}. Sparse identification of nonlinear dynamics and partial differential equations \citep{brunton2016discovering,rudy2017data,messenger2021weak}, implicit and ensemble formulations \citep{kaheman2020sindy,fasel2022ensemble}, and latent-coordinate discovery \citep{champion2019data,bakarji2023discovering} have extended the approach to dynamical systems. Neural, transformer, and parallel-enumeration systems have in turn substantially enlarged the scale and complexity of the expression spaces that can be searched \citep{udrescu2020ai,udrescu2020aip,cranmer2020discovering,petersen2019deep,biggio2021neural,kamienny2022end,landajuela2022unified,shojaee2023transformer,ruan2026discovering}.

An expression that interpolates a dataset is nevertheless not automatically an engineering law, because predictive fit constrains neither physical admissibility nor behavior outside the sampled conditions: a candidate may add incompatible physical quantities, violate objectivity or conservation, become singular inside the intended operating envelope, imply negative dissipation, or conceal a regime transition behind a smooth fit. The distinction is particularly consequential because engineering equations enter numerical solvers and inform the selection of materials, process windows, loads, and safety margins where verification and validation are treated as separate obligations \citep{oberkampf2010verification,roy2011comprehensive}. Benchmark studies show that random in-domain test splits can overstate discovery performance, and they recommend evaluation under shifted domains, sampling distributions, and noise levels \citep{la2021contemporary,aldeia2025call,shojaee2025llm,kahlmeyer2026erbench}. Prior-guided work describes the same hazard as a pseudo-equation failure mode, in which predictive fit is achieved without adequate scientific consistency \citep{xiao2026prior}.

Several research lines address parts of this problem, although each typically supplies one ingredient rather than an integrated statement of trust. Dimensional restrictions, data-driven Buckingham--Pi discovery, exact unit equivariance, invariant architectures, and physics-informed learning improve admissibility \citep{buckingham1914physically,durasevic2020fitness,bakarji2022dimensionally,villar2023dimensionless,ling2016reynolds,raissi2019physics,karniadakis2021physics,willard2022integrating}. Hybrid-system identification represents multiple local dynamics \citep{mangan2019model}, while ensembles and conformal methods quantify predictive dispersion and finite-sample coverage \citep{lakshminarayanan2017simple,ovadia2019can,romano2019conformalized,tibshirani2019conformal,Angelopoulos2023Conformal}. Bayesian, constrained, and adaptive experimental-design methods select informative observations under cost or risk restrictions \citep{mackay1992information,chaloner1995bayesian,sui2015safe,gardner2014bayesian,foster2020unified,foster2021deep}, and active symbolic-regression studies have begun to couple equation search with data acquisition \citep{ansari2022iterative,medina2023active}. Symbolic simplification, interval analysis, and satisfiability tools provide complementary mechanisms for verifying stated properties of a fixed expression \citep{katz2017reluplex,gowal2018effectiveness,neher2007taylor}. These capabilities are usually applied as separate stages, and the resulting equation is rarely delivered with a persistent, machine-readable statement of where, why, and at what evidentiary level it can be trusted.

The central premise of this work is that engineering equation discovery should be formulated jointly as law identification, regime inference, qualification, verification, and model discrimination. We propose \Credo (Credibility-aware Regime and Equation Discovery with Optimization and Artificial Intelligence), a framework whose primary scientific artifact is the Equation Passport. The Passport extends the reporting logic of model cards \citep{mitchell2019model} from predictive models to mathematical laws, in the form of a versioned mathematical and computational record. It couples an equation to its assumptions, types, regime, domain, uncertainty, verification evidence, failure record, provenance, and next discriminating experiment. Throughout the paper, \emph{qualified} means supported by explicitly stated empirical and computational evidence over a bounded domain, and a property is called \emph{verified} only when the associated method and domain justify that statement. Neither term implies that an empirical law has been proven universally true or approved by a regulatory authority, which keeps the vocabulary aligned with established verification and validation practice \citep{oberkampf2010verification}.

This position is consistent with developments in data-driven mechanics, where admissibility has long been treated as a first-class modeling requirement \citep{coleman1963thermodynamics}. Data-driven computational mechanics avoids committing to a preselected constitutive form \citep{kirchdoerfer2016data,leygue2018data,eggersmann2021model}, and thermodynamics-based neural models encode constitutive restrictions directly in the architecture \citep{masi2021thermodynamics,vlassis2021sobolev}. Symbolic and sparse approaches recover interpretable plasticity and generalized-standard-material models from full-field or stress--strain data \citep{bomarito2021development,flaschel2023automated,Flaschel2023Brain}. These studies demonstrate the value of physics-aware representations, and they motivate explicit validity domains and prospective model discrimination when a discovered relation is transferred to new loading paths or processing conditions.

The present paper makes six contributions, which together define the proposed framework, specify its principal artifact, and delimit the evidence offered in its support. First, the paper formulates a physically typed symbolic language that carries units, tensor rank, reference frame, variable role, and interval enclosure through equation search. Second, it defines a Bayesian mixture-of-symbolic-experts model that jointly represents local equations, latent regimes, uncertain transition surfaces, and structural alternatives. The framework further introduces the Equation Passport as a persistent engineering artifact with explicit symbolic, interval, finite-grid, failed, inconclusive, and not-checked evidence states. Complementing this artifact, the proposed methodology establishes a domain-limited qualification rule and a safety-constrained information objective for selecting experiments that discriminate among plausible equations. The paper additionally provides a deterministic proof-of-mechanism demonstrator, supported by replicated benchmarks and control studies that probe the conditions under which a regime-aware model should not be preferred. Lastly, the study evaluates that demonstrator on four experimental datasets from pipe flow, ship hydrodynamics, and laser powder-bed fusion \citep{nikuradse1950laws,mckeon2004friction,gerritsma1981geometry,akbari2022meltpoolnet}. The comparison covers seven baselines, including three symbolic-regression systems, under interpolation, specimen-transfer, and extrapolation protocols.

The distinction between the proposed architecture and the executable demonstrator is essential to the interpretation of every number reported in this paper. The demonstrator does not perform unrestricted expression-tree search, continuous-domain formal certification, or learned chance-constrained safety filtering; it instantiates a transparent subset that can be audited without specialized software. This scope supports reproducibility and prevents the synthetic and experimental results from being read as evidence that every architectural element has been implemented or validated. The remainder of the paper proceeds from context to evidence: \cref{sec:related} positions the framework within the literature, \cref{sec:formulation} states the joint inference problem and the Equation Passport, and \cref{sec:method} develops the architecture. \Cref{sec:experiments} then specifies the synthetic benchmarks, the experimental datasets, and the baselines, while \cref{sec:results} reports and interprets the results together with their scope boundaries. Subsequently, \Cref{sec:am} presents a prospective additive-manufacturing protocol that addresses those boundaries in the intended application domain, and \cref{sec:conclusion} summarizes the findings.

\section{Related work and unresolved gap}
\label{sec:related}

Classical symbolic regression searches expression trees for parsimonious formulas, historically through evolutionary operators applied to a population of candidate programs \citep{koza1992genetic,schmidt2009distilling}. Sparse identification instead assumes a candidate library and selects a small number of active terms \citep{brunton2016discovering,rudy2017data}, while numeric--symbolic neural hybrids learn differential operators directly from data \citep{LONG2019108925}. Weak-form and implicit variants improve tolerance to measurement noise or handle governing equations that are not explicit in the target variable \citep{messenger2021weak,kaheman2020sindy}. Neural and transformer approaches amortize aspects of expression generation \citep{petersen2019deep,biggio2021neural,kamienny2022end,landajuela2022unified,shojaee2023transformer}, and physics-inspired decomposition and parallel enumeration improve search efficiency \citep{udrescu2020ai,udrescu2020aip,ruan2026discovering}. Open implementations and community benchmarks have helped standardize comparative evaluation \citep{cranmer2023interpretable,la2021contemporary}, and materials-science applications illustrate the value of symbolic regression for interpretable structure--property relations \citep{wang2019symbolic}. These methods primarily optimize a combination of predictive loss and expression complexity, and recent benchmarks caution that in-domain prediction and exact symbolic recovery do not fully measure robustness under distributional or domain shift \citep{aldeia2025call,shojaee2025llm,kahlmeyer2026erbench}.

Complementary work constrains the hypothesis space with physical knowledge rather than relying on data fit alone, either through the training objective or through the architecture itself. Physics-informed neural networks embed differential equations in training objectives \citep{raissi2019physics,karniadakis2021physics}, although they can exhibit optimization pathologies under stiffness, loss imbalance, or discontinuities \citep{krishnapriyan2021characterizing,wang2021understanding}. Broader scientific-knowledge integration includes architectural restrictions, soft residual penalties, hybrid models, and differentiable simulators \citep{willard2022integrating}. Exact unit equivariance and dimension-aware search prevent a major class of nonsensical expressions \citep{durasevic2020fitness,bakarji2022dimensionally,villar2023dimensionless}, and invariant tensor bases enforce frame consistency in turbulence and constitutive modeling \citep{ling2016reynolds}. Hamiltonian and Lagrangian networks similarly demonstrate that a structural inductive bias improves long-horizon behavior in conservative mechanical systems \citep{greydanus2019hamiltonian,cranmer2020lagrangian}. Mechanics imposes especially demanding requirements, because thermodynamic consistency, convexity, objectivity, and stable numerical integration can matter as much as pointwise error \citep{coleman1963thermodynamics,haghighat2021physics,kirchdoerfer2016data,leygue2018data,masi2021thermodynamics,vlassis2021sobolev,bomarito2021development,flaschel2023automated,Flaschel2023Brain}. The unresolved issue is how to attach these restrictions to an explicit, regime-dependent validity statement and to update that statement when new evidence becomes available.

Regime structure itself has a long history outside symbolic regression, and that literature supplies the estimation tools on which the present demonstrator relies. Switching regression estimates separate linear laws on either side of an unknown threshold \citep{quandt1958estimation}, and later work provides estimators, tests, and exact dynamic-programming algorithms for one or several breakpoints \citep{muggeo2003estimating,bai1998estimating,auger1989algorithms}. Adaptive spline methods place knots automatically in several dimensions \citep{friedman1991multivariate}, mixtures of experts replace hard thresholds by learned gates \citep{jacobs1991adaptive,jordan1994hierarchical}, and hybrid-system identification partitions the regressor space among affine or sparse submodels \citep{ferrari2003clustering,paoletti2007identification,mangan2019model}. Within symbolic regression, Bayesian samplers return a posterior over closed-form expressions \citep{guimera2020bayesian}, and reasoning-based systems test candidate formulas for derivability from background axioms \citep{cornelio2023combining}. These methods determine where a relation changes or how plausible an expression is, yet they do not attach to each local law a typed representation, a qualified domain, calibrated intervals, and a discriminating experiment. \Credo adopts their estimators where appropriate and contributes the evidential structure that surrounds them, which is why the breakpoint search of the demonstrator is deliberately classical.

A further body of work quantifies how far a fitted model can be trusted once it has been obtained, and it separates predictive reliability from scientific admissibility. Deep ensembles provide a practical estimate of predictive dispersion \citep{lakshminarayanan2017simple}, but that estimate can degrade under dataset shift \citep{ovadia2019can}, and it conflates reducible and irreducible uncertainty unless the two are modeled separately \citep{hullermeier2021aleatoric}. Conformal prediction offers finite-sample marginal coverage under exchangeability \citep{vovk2005algorithmic,lei2018distribution}, together with extensions for selected forms of covariate shift and for departures from exchangeability \citep{romano2019conformalized,tibshirani2019conformal,barber2023conformal,Angelopoulos2023Conformal}. Selective prediction complements coverage guarantees by allowing a model to abstain on inputs where its error is likely to be large, at the price of reduced coverage of the input space \citep{chow1970optimum,geifman2017selective}. Interval methods and neural-network verification can conversely establish bounded properties of a fixed mathematical object over a bounded domain \citep{moore2009introduction,katz2017reluplex,gowal2018effectiveness,neher2007taylor}, yet they cannot determine whether that object is the correct empirical law. \Credo therefore distinguishes property verification from validation against observations and from discrimination among competing scientific hypotheses, following the separation maintained in computational-science practice \citep{roy2011comprehensive,kennedy2001bayesian}.

The final ingredient is the deliberate acquisition of observations that resolve competing explanations rather than merely reducing predictive variance. Bayesian experimental design formalizes acquisition through expected information gain \citep{lindley1956measure,mackay1992information,chaloner1995bayesian}, and the classical model-discrimination criterion places runs where rival mechanistic models disagree most \citep{box1967discrimination}. Query-by-committee transfers the same idea to learning systems \citep{seung1992query}, while modern methods support constrained, safe, and adaptive designs \citep{sui2015safe,gardner2014bayesian,foster2020unified,foster2021deep}. In symbolic regression, iterative transport-equation learning and committee-based querying have shown that active acquisition can reduce the observations required for equation recovery \citep{ansari2022iterative,medina2023active}. \Credo extends this perspective by making the acquisition target the complete Equation Passport: structural model identity, regime boundary, parameter uncertainty, validity boundary, and failure set. Candidate experiments are additionally subject to explicit cost, observability, and safety restrictions, so that informativeness is never pursued outside an admissible envelope.

To the best of our knowledge, no established method family routinely returns a symbolic law together with an inferred regime map, a physically typed representation, a qualified validity set, and calibrated predictive intervals. Nor is such a law usually accompanied by a property-specific verification record, provenance, counterexamples, and a proposed discriminating experiment. Individual methods provide important subsets of these capabilities, so the novelty claimed here is the joint formulation and the Passport as the persistent object connecting discovery, qualification, verification, and experimental design. \Cref{tab:comparison} summarizes this positioning at the level of capabilities rather than performance, using three grades to separate primary, partial, and external support. The last two rows deliberately distinguish the proposed architecture from the demonstrator executed in this study, which receives only partial credit for symbolic search, typed physics, calibrated uncertainty, and the machine-readable record.

\begin{table}[H]
\centering
\caption{Capability-level comparison of method families. A filled circle ($\bullet$) denotes a primary explicit capability, a dotted circle ($\odot$) denotes partial or readily extensible support, and an open circle ($\circ$) denotes a capability that is typically external to the method}
\label{tab:comparison}
\footnotesize
\setlength{\tabcolsep}{3pt}
\begin{tabularx}{\textwidth}{@{}Y*{7}{c}@{}}
\toprule
Method family & \shortstack{Symbolic\\law} & \shortstack{Multiple\\regimes} & \shortstack{Typed\\physics} & \shortstack{Explicit\\validity set} & \shortstack{Calibrated\\uncertainty} & \shortstack{Active\\design} & \shortstack{Machine-readable\\passport} \\
\midrule
Sparse discovery / SINDy \citep{brunton2016discovering,rudy2017data} & $\bullet$ & $\circ$ & $\circ$ & $\circ$ & $\circ$ & $\circ$ & $\circ$ \\
Hybrid-SINDy \citep{mangan2019model} & $\bullet$ & $\bullet$ & $\circ$ & $\circ$ & $\circ$ & $\circ$ & $\circ$ \\
AI Feynman / deep symbolic regression \citep{udrescu2020ai,petersen2019deep} & $\bullet$ & $\circ$ & $\odot$ & $\circ$ & $\circ$ & $\circ$ & $\circ$ \\
Physics-guided symbolic regression \citep{neumann2020new,xiao2026prior} & $\bullet$ & $\circ$ & $\bullet$ & $\odot$ & $\circ$ & $\circ$ & $\circ$ \\
Active symbolic regression \citep{ansari2022iterative,medina2023active} & $\bullet$ & $\circ$ & $\odot$ & $\circ$ & $\odot$ & $\bullet$ & $\circ$ \\
Constitutive discovery \citep{bomarito2021development,flaschel2023automated} & $\bullet$ & $\odot$ & $\bullet$ & $\circ$ & $\odot$ & $\circ$ & $\circ$ \\
Segmented and hybrid-system identification \citep{bai1998estimating,paoletti2007identification} & $\odot$ & $\bullet$ & $\circ$ & $\circ$ & $\odot$ & $\circ$ & $\circ$ \\
Bayesian and reasoning-guided symbolic regression \citep{guimera2020bayesian,cornelio2023combining} & $\bullet$ & $\circ$ & $\odot$ & $\circ$ & $\odot$ & $\circ$ & $\circ$ \\
\Credo proposed architecture & $\bullet$ & $\bullet$ & $\bullet$ & $\bullet$ & $\bullet$ & $\bullet$ & $\bullet$ \\
Present demonstrator & $\odot$ & $\bullet$ & $\odot$ & $\bullet$ & $\odot$ & $\bullet$ & $\odot$ \\
\bottomrule
\end{tabularx}
\end{table}

\section{Problem formulation and the Equation Passport}
\label{sec:formulation}

The gap identified above is addressed by stating discovery, regime inference, and qualification as a single probabilistic problem, which begins from a precise description of the available data. Let an engineering dataset be
\begin{equation}
\D=\left\{\left(\bm{x}_i,y_i,\bm{m}_i,\bm{b}_i,s_i\right)\right\}_{i=1}^{N},
\label{eq:data}
\end{equation}
where $\bm{x}_i\in\X\subset\R^d$ contains measured or constructed variables, $y_i\in\R$ is the response, $\bm{m}_i$ contains engineering metadata, $\bm{b}_i$ denotes boundary and initial conditions, and $s_i$ identifies the source or fidelity. Writing $\tilde{\bm{x}}_i=(\bm{x}_i,\bm{m}_i,\bm{b}_i)$ for the augmented covariate, a latent regime $z_i\in\{1,\ldots,R\}$ selects a local law according to
\begin{align}
 y_i&=f_{z_i}(\bm{x}_i;\bm{\theta}_{z_i})+\varepsilon_i,
 \qquad \varepsilon_i\sim\mathcal{N}\!\left(0,\sigma_{z_i}^{2}\right),
 \label{eq:locallaw}\\
 z_i&\sim\mathrm{Categorical}\!\left(\bm{\pi}(\tilde{\bm{x}}_i;\bm{\phi})\right),
\label{eq:mixture}
\end{align}
with regime gate $\bm{\pi}$ taking values on the probability simplex, in the manner of a mixture of experts \citep{jacobs1991adaptive,jordan1994hierarchical}. The number of regimes $R$, the symbolic structures $f_r$, the parameters $\bm{\theta}_r$, and the gate parameters $\bm{\phi}$ are all uncertain, so the scientific objective is the posterior over admissible model families,
\begin{equation}
p\!\left(R,\{f_r,\bm{\theta}_r\}_{r=1}^{R},\bm{\phi}\mid\D,\Kcal\right),
\label{eq:posterior}
\end{equation}
where $\Kcal$ encodes units, tensor roles, symmetries, conservation statements, stability requirements, safety restrictions, and prior engineering knowledge. The validity domains $\Omega_r$ are not parameters of this generative model; they are decision sets derived from the posterior and from declared thresholds, as specified in \cref{subsec:validity}.

For each retained regime $r$, \Credo assembles the posterior summary and the associated evidence into an Equation Passport,
\begin{equation}
\EP_r=\left\langle
f_r,\mathcal{A}_r,\Omega_r,p(\bm{\theta}_r\mid\D,\Kcal),
\C_r,\Ucal_r,\F_r,\Pcal_r,e_r^{\star}
\right\rangle,
\label{eq:passport}
\end{equation}
where $\mathcal{A}_r$ is the assumption set, $\Omega_r$ is the qualified domain, $\C_r$ stores verification records, and $\Ucal_r$ stores uncertainty and calibration information. The remaining entries hold the counterexamples and observed failures $\F_r$, the provenance $\Pcal_r$, and the recommended next experiment $e_r^{\star}$. The Passport is versioned, so new observations update the posterior, the validity set, and the failure record rather than silently replacing the equation. \Cref{tab:passport} lists the minimal machine-readable fields, each of which corresponds to one entry of \eqref{eq:passport} or to metadata required to reproduce it. The provenance and data fields follow the findability and reusability principles adopted for scientific data stewardship \citep{wilkinson2016fair}, and a compact schema is given in Appendix~\ref{app:schema}.

\begin{table}[H]
\centering
\caption{Minimal machine-readable fields of an Equation Passport}
\label{tab:passport}
\small
\begin{tabularx}{\textwidth}{@{}p{0.16\textwidth}Y@{}}
\toprule
Field & Required content \\
\midrule
Law & Symbolic or declared functional form, constants, canonical representation, and complexity \\
Types & SI dimensions, scalar/vector/tensor role, reference frame, and symmetry \\
Assumptions & State variables, neglected mechanisms, boundary and initial conditions \\
Regime & Gate, transition surface, confidence, and neighboring regimes \\
Validity & Qualified domain, covariate-support statistic, uncertainty threshold, and exclusion rules \\
Uncertainty & Structural, regime, parameter, aleatoric, and calibrated predictive components \\
Verification & Property, domain, method, tolerance, evidence level, status, and timestamp \\
Failures & Counterexamples, singularities, solver failures, and violated restrictions \\
Provenance & Data hashes, processing, sensors, simulations, code version, and environment \\
Next test & Admissible experiment, expected utility, cost, observability, and stop rule \\
\bottomrule
\end{tabularx}
\end{table}

The verification field requires particular care, because the strength of a recorded statement depends on the method that produced it and on the domain over which that method was applied. Let $c_j(f_r,\bm{x})$ be a constraint function for property $j$, defined so that $c_j\leq0$ represents satisfaction at the point $\bm{x}$. A continuous-domain verification statement is justified only when the selected method establishes a bound of the form
\begin{equation}
\sup_{\bm{x}\in\Omega_r}c_j\!\left(f_r,\bm{x}\right)\leq\epsilon_j,
\qquad j\in\mathcal{J}_{\mathrm{verified}},
\label{eq:continuousverify}
\end{equation}
where $\epsilon_j\geq0$ is a declared numerical tolerance. Such a result may be labeled \status{passed\_symbolically} or \status{passed\_by\_interval}, depending on whether exact manipulation or a rigorous enclosure produced it \citep{moore2009introduction}. A finite-grid assessment instead reports the sampled violation rate
\begin{equation}
\widehat V_j(\mathcal{G})=
\frac{100}{|\mathcal{G}|}
\sum_{\bm{x}\in\mathcal{G}}
\ind\!\left[c_j(f_r,\bm{x})>\epsilon_j\right],
\label{eq:gridviolation}
\end{equation}
which provides no guarantee between sampled points and must be labeled \status{passed\_on\_grid} when $\widehat V_j=0$. An inconclusive enclosure or solver result remains \status{inconclusive} and is never converted to a pass, which prevents empirical checks from being reported as formal certificates; the complete status vocabulary is tabulated in Appendix~\ref{app:status}.

\section{Methodology}
\label{sec:method}

\begin{figure}[H]
\centering
\includegraphics[width=\textwidth]{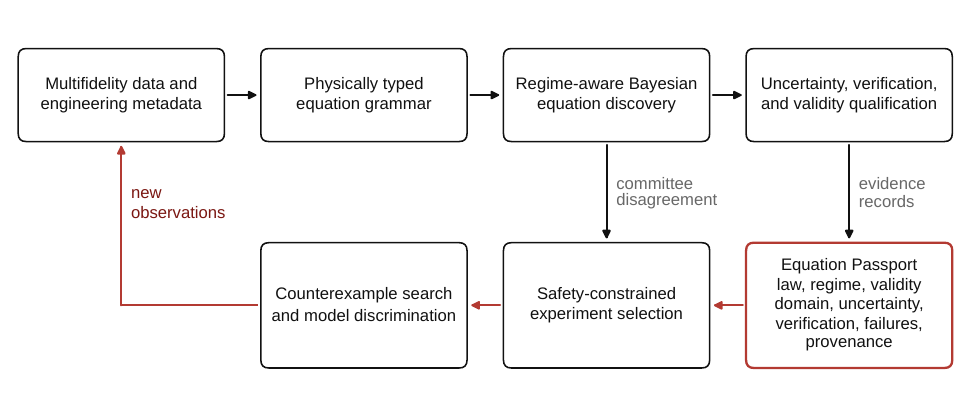}
\caption{\Credo closed loop. Black arrows mark the forward path from data to qualified evidence, and red arrows mark the feedback path through experiment selection, model discrimination, and new observations. The Equation Passport, outlined in red, is the persistent record that connects the two paths}
\label{fig:architecture}
\end{figure}

The formulation above is realized as a closed loop in which each stage produces evidence that the next stage consumes, and \cref{fig:architecture} shows this loop with the forward path in black and the feedback path in red. Engineering data and metadata define a physically typed search space, within which regime-aware discovery generates competing local equations and candidate transition surfaces. Uncertainty estimation, support assessment, and property checks then convert each retained equation into a versioned Equation Passport, which in turn drives experiment selection and counterexample search. The outcomes of these two activities return to the dataset as new observations, so that every pass through the loop revises the posterior, the validity sets, and the failure records. The upper row contains capabilities that the present demonstrator instantiates only in restricted form, a distinction that \cref{subsec:active} and Appendix~\ref{app:mapping} make explicit.

\subsection{Typed symbolic grammar and regime-aware Bayesian model}
\label{subsec:grammar}

The search space is restricted before any data are fitted, so that physically inadmissible expressions are never scored and cannot be favored by an accidental agreement with noisy observations. Every terminal and intermediate expression $q$ is assigned a type
\begin{equation}
\tau(q)=\left(\bm{d}(q),\rho(q),\chi(q),\eta(q),\mathcal{I}(q)\right),
\label{eq:type}
\end{equation}
where $\bm{d}(q)\in\mathbb{Q}^{K}$ is the vector of exponents on the $K$ base dimensions, $\rho$ is the tensor rank, and $\chi$ identifies the coordinate or material frame. The remaining entries distinguish state, rate, history, and control variables through $\eta$ and carry an interval enclosure $\mathcal{I}$ of the admissible values. Grammar productions are accepted only when their type rules are satisfied, and for scalar operands these rules read
\begin{equation}
\begin{aligned}
\bm{d}(a\pm b)&=\bm{d}(a)\quad\text{only if }\bm{d}(a)=\bm{d}(b), &
\bm{d}(ab)&=\bm{d}(a)+\bm{d}(b),\\
\bm{d}(a/b)&=\bm{d}(a)-\bm{d}(b), &
\bm{d}(a^{p})&=p\,\bm{d}(a)\quad\text{for constant }p\in\mathbb{Q},\\
\bm{d}(\exp a)&=\bm{0}\quad\text{only if }\bm{d}(a)=\bm{0}, &
\bm{d}(\sin a)&=\bm{0}\quad\text{only if }\bm{d}(a)=\bm{0}.
\end{aligned}
\label{eq:dimensionrules}
\end{equation}
An expression such as $\exp(a)$ with $\bm{d}(a)\neq\bm{0}$ is therefore rejected rather than assigned a dimensionless output, in keeping with the requirement of dimensional homogeneity \citep{buckingham1914physically}. Tensor contractions are permitted only for compatible indices, and objectivity can be imposed through invariant bases or equivariant operators \citep{ling2016reynolds,villar2023dimensionless}. Protected operators may prevent floating-point exceptions during search, but a protected numerical evaluation does not qualify the corresponding unprotected engineering equation. Singularities consequently remain recorded Passport failures unless the affected region of the input space is explicitly excluded from the qualified validity set.

Hard restrictions define the support of the model prior, whereas uncertain scientific knowledge enters through soft penalties or probabilistic priors. Denoting by $\mathcal{H}_j$ the set of expressions that satisfy hard restriction $j$, the structural prior is
\begin{equation}
p(f\mid\Kcal)\propto p_0(f)
\prod_{j\in\mathcal{J}_{\mathrm{hard}}}
\ind\!\left[f\in\mathcal{H}_j\right],
\label{eq:hardprior}
\end{equation}
where $p_0$ is a base distribution over typed expressions that typically decreases with expression size. This separation matters because an incorrect hard restriction excludes the true law irrecoverably, whereas a soft prior can be relaxed and examined through sensitivity analysis. Every hard restriction therefore carries a provenance record and a stated rationale in the assumption set $\mathcal{A}_r$, which allows a reviewer to trace any exclusion back to its justification.

Given the typed space, the regime-aware model factorizes so that the gate is counted once and the local laws are conditionally independent given the regime assignments. With $\mathcal{S}=\{f_r\}_{r=1}^{R}$ the collection of symbolic structures, $\bm{\theta}$ the stacked parameters, and $\tilde{\bm{X}}$ the augmented covariates, the joint density is
\begin{equation}
\begin{aligned}
p\!\left(\bm{y},\bm{z},R,\mathcal{S},\bm{\theta},\bm{\phi}\mid\tilde{\bm{X}},\Kcal\right)
={}&p(R\mid\Kcal)\,p(\mathcal{S}\mid R,\Kcal)\,
 p(\bm{\theta}\mid\mathcal{S},R,\Kcal)\,p(\bm{\phi}\mid R,\Kcal)\\
&\times\prod_{i=1}^{N}
 p(z_i\mid\tilde{\bm{x}}_i,\bm{\phi},R)\,
 p(y_i\mid z_i,\bm{x}_i,\mathcal{S},\bm{\theta}).
\end{aligned}
\label{eq:factorization}
\end{equation}
For a variational approximation $q(R,\mathcal{S},\bm{\theta},\bm{\phi},\bm{z})$, the evidence lower bound is
\begin{equation}
\begin{aligned}
\mathcal{L}_{\mathrm{ELBO}}
&=\mathbb{E}_{q}\!\left[
\log p(\bm{y},\bm{z},R,\mathcal{S},\bm{\theta},\bm{\phi}\mid\tilde{\bm{X}},\Kcal)
-\log q(R,\mathcal{S},\bm{\theta},\bm{\phi},\bm{z})
\right]\\
&\leq\log p(\bm{y}\mid\tilde{\bm{X}},\Kcal),
\end{aligned}
\label{eq:elbo}
\end{equation}
and a practical search objective may augment \eqref{eq:elbo} with explicit complexity and soft-constraint penalties,
\begin{equation}
\mathcal{L}_{\mathrm{practical}}
=
\mathcal{L}_{\mathrm{ELBO}}
-\lambda_c\,\mathbb{E}_q[\complexity(\mathcal{S})]
-\lambda_s\,\mathbb{E}_q[C_{\mathrm{soft}}(\mathcal{S},\bm{\theta})],
\qquad \lambda_c,\lambda_s\geq0,
\label{eq:practicalobjective}
\end{equation}
provided that equivalent terms have not already been encoded in the prior. The structural posterior may be approximated with evolutionary populations, sequential Monte Carlo, grammar-guided tree search, or a neural proposal model. Coefficients are optimized conditionally on each structure and are then given a local Laplace, bootstrap, or variational treatment to represent parameter uncertainty. A sparsity prior, a marginal-likelihood criterion such as the Bayesian information criterion, or a nonparametric gate controls the number of regimes that the posterior retains \citep{schwarz1978estimating,kass1995bayes}. Minimum effective sample sizes and transition-complexity restrictions further reduce the risk that the gate interprets noise as a new physical regime, a risk that \cref{sec:results} quantifies with a null control. \Cref{alg:credo} assembles these steps into the complete discovery, qualification, and update loop, in which the inner iteration refines the posterior population and the outer steps generate and audit the Passports.

\begin{algorithm}[H]
\SetKwInOut{KwIn}{Input}
\SetKwInOut{KwOut}{Output}
\KwIn{Data $\D$, engineering knowledge $\Kcal$, search budget $B$, qualification thresholds $\bm{\tau}$}
\KwOut{Versioned Passports $\{\EP_r\}_{r=1}^{R}$ and next experiment $e^{\star}$}
Initialize a posterior population of typed symbolic experts and regime gates\;
\Repeat{posterior stabilization or exhaustion of $B$}{
  propose typed symbolic structures and candidate regime partitions\;
  reject candidates that violate the hard restrictions in \eqref{eq:hardprior}\;
  fit coefficients and gate parameters\;
  update structural, parameter, and regime uncertainty\;
  retain a Pareto set balancing predictive evidence, complexity, and soft physical penalties\;
}
Construct provisional validity sets from support, regime confidence, uncertainty, and property checks\;
Search the provisional sets for symbolic, interval, numerical, and empirical counterexamples\;
Calibrate predictive intervals within declared exchangeability groups\;
Generate versioned Equation Passports\;
Select the next admissible experiment through expected model discrimination\;
\caption{Proposed \Credo discovery, qualification, and update loop}
\label{alg:credo}
\end{algorithm}

\subsection{Qualification, calibration, and verification}
\label{subsec:validity}

Once candidate laws are available, the framework determines where each law is supported by evidence rather than where it merely returns a finite value. Let $s(\bm{x})$ be a covariate-only support score such as leverage, density, or nearest-neighbor distance, and let $u_r(\bm{x})$ be an epistemic-uncertainty measure. Let further $\pi_r(\bm{x})$ denote the regime confidence, $v_r(\bm{x})\in\{0,1\}$ an indicator of detected physical or numerical violations, and $w_{r,\alpha}(\bm{x})$ the width of a calibrated predictive interval at miscoverage level $\alpha$. The qualified domain is then
\begin{equation}
\begin{aligned}
\widehat{\Omega}_r(\bm{\tau})=\big\{\bm{x}\in\X:\;
&\pi_r(\bm{x})\geq\tau_{\pi},\;\;
s(\bm{x})\leq\tau_s,\;\;
u_r(\bm{x})\leq\tau_u,\\
&v_r(\bm{x})=0,\;\;
w_{r,\alpha}(\bm{x})\leq\tau_w
\big\},
\end{aligned}
\label{eq:validity}
\end{equation}
with thresholds $\bm{\tau}=(\tau_{\pi},\tau_s,\tau_u,\tau_w)$ declared before evaluation. A point outside $\widehat{\Omega}_r$ is not necessarily physically impossible or unsafe; it is unqualified by the current evidence, which makes abstention an explicit and auditable outcome in the sense of selective prediction \citep{chow1970optimum,geifman2017selective}. The boundary of $\widehat{\Omega}_r$ is itself uncertain, because it inherits the sampling variability of every quantity in \eqref{eq:validity}, and it should be reported with a confidence or credible band.

Response-dependent conformal scores are kept separate from the covariate-only support rule, so that the qualification decision never uses the response at the point being qualified. For a calibration group $g$ with index set $\mathcal{I}_g$ and size $n_g$, held out from fitting, the absolute-residual scores are
\begin{equation}
A_i^{(g)}=
\left|y_i-\widehat f_{\widehat z_i}(\bm{x}_i)\right|,
\qquad i\in\mathcal{I}_{g},
\label{eq:conformalscore}
\end{equation}
and the split-conformal radius is the order statistic
\begin{equation}
q_{1-\alpha}^{(g)}=
\begin{cases}
A_{(k)}^{(g)}, & k=\lceil(n_g+1)(1-\alpha)\rceil\leq n_g,\\[2pt]
+\infty, & k>n_g,
\end{cases}
\label{eq:conformalquantile}
\end{equation}
where $A_{(1)}^{(g)}\leq\cdots\leq A_{(n_g)}^{(g)}$ are the ordered scores. For a new point $\bm{x}$ in group $g$, the interval
\begin{equation}
\mathcal{C}_{\alpha}(\bm{x})=
\left[
\widehat f(\bm{x})-q_{1-\alpha}^{(g)},\;
\widehat f(\bm{x})+q_{1-\alpha}^{(g)}
\right]
\quad\text{satisfies}\quad
\Pr\!\left[y\in\mathcal{C}_{\alpha}(\bm{x})\right]\geq1-\alpha
\label{eq:conformalinterval}
\end{equation}
whenever the calibration and new observations are exchangeable \citep{vovk2005algorithmic,lei2018distribution}. The guarantee is marginal over the calibration sample and the new point rather than conditional on a particular input, and it is not claimed under arbitrary domain shift \citep{tibshirani2019conformal,barber2023conformal}. The Passport accordingly records the calibration population, the exchangeability assumption, the empirical coverage, and the interval width for every calibration group.

Calibrated intervals summarize the total predictive uncertainty at a point, whereas design decisions require a separation of that uncertainty into its reducible and irreducible sources. Conditioning successively on symbolic structure $\mathcal{S}$, regime $z$, and parameters $\bm{\theta}$, the law of total variance decomposes the posterior predictive variance as
\begin{equation}
\begin{aligned}
\Var(y\mid\bm{x},\D)={}&
\underbrace{\mathbb{E}_{\mathcal{S},z,\bm{\theta}}
\!\left[\sigma_z^2\right]}_{\text{aleatoric}}
+
\underbrace{\mathbb{E}_{\mathcal{S},z}
\!\left[\Var_{\bm{\theta}\mid\mathcal{S},z}
\!\left(f_z(\bm{x};\bm{\theta}_z)\right)\right]}_{\text{parameter}}\\
&+
\underbrace{\mathbb{E}_{\mathcal{S}}
\!\left[\Var_{z\mid\mathcal{S}}
\!\left(\mathbb{E}_{\bm{\theta}\mid\mathcal{S},z}
\!\left[f_z(\bm{x};\bm{\theta}_z)\right]\right)\right]}_{\text{regime}}
+
\underbrace{\Var_{\mathcal{S}}
\!\left(\mathbb{E}_{z,\bm{\theta}\mid\mathcal{S}}
\!\left[f_z(\bm{x};\bm{\theta}_z)\right]\right)}_{\text{structure}},
\end{aligned}
\label{eq:uq}
\end{equation}
where all expectations and variances are taken under the posterior given $\D$ at the fixed input $\bm{x}$. The first term is irreducible at fixed measurement quality, while the remaining three are epistemic and can be reduced by additional or better-placed observations \citep{hullermeier2021aleatoric}. Bootstrap populations, posterior samples, or predictive ensembles provide practical approximations to these terms when exact posterior moments are unavailable \citep{efron1979bootstrap,lakshminarayanan2017simple}. The decomposition is informative only for sources that are actually represented, so a fixed-basis demonstrator cannot estimate unrestricted structural uncertainty.

Verification then proceeds through four levels of increasing empirical content, each of which writes a record to $\C_r$ with the method, domain, and outcome of the check. Structural verification covers units, variable roles, tensor contractions, allowed operations, and canonical simplification, and it requires no data beyond the declared types. Physical verification addresses conservation, invariance, positivity, monotonicity, convexity, dissipation, stability, or another explicitly declared property. Numerical verification comprises singularity search, interval enclosure, floating-point sensitivity, integration stability, and solver convergence over a prescribed test matrix. Finally, empirical qualification and model discrimination test held-out regimes, materials, machines, and trajectories, together with experiments selected where plausible equations disagree.

Symbolic simplification can establish exact identities, and interval arithmetic or Taylor models can enclose nonlinear expressions over bounded boxes, with branch-and-bound subdividing inconclusive regions \citep{moore2009introduction,neher2007taylor}. Satisfiability and neural-network verification tools can additionally assess auxiliary learned gates, whose piecewise-linear structure is not amenable to symbolic simplification \citep{katz2017reluplex,gowal2018effectiveness}. A failed check produces a counterexample $\bm{x}^{\dagger}$ that is stored in $\F_r$, and the method, tolerance, domain, and evidence level are recorded for every check.

\subsection{Experiment selection and scope of the demonstrator}
\label{subsec:active}

The final stage of the loop selects the observation that is expected to resolve the most consequential remaining uncertainty, subject to the cost and safety restrictions of the laboratory or production environment. Let $M$ index competing structural hypotheses and $Z$ the regime assignment, and let an experiment $e$ specify controllable variables, material, geometry, sensor configuration, and fidelity. The full architecture proposes
\begin{equation}
e^{\star}=\argmax_{e\in\E_{\mathrm{safe}}}
\frac{
\MI(M;Y_e\mid\D)
+\beta\,\MI(Z;Y_e\mid\D)
+\gamma\,\mathbb{E}[\Delta\Omega(e)]
}{c(e)},
\qquad\beta,\gamma\geq0,
\label{eq:active}
\end{equation}
where $\MI(\cdot\,;\cdot\mid\D)$ denotes mutual information under the current posterior \citep{lindley1956measure}, $\Delta\Omega(e)$ represents the expected clarification or expansion of the validity domain, and $c(e)>0$ is the experimental cost. The safe set $\E_{\mathrm{safe}}\subseteq\E$ contains the experiments that satisfy chance or robust restrictions of the form
\begin{equation}
\Pr\!\left[g_j(e,Y_e)\leq0\mid\D\right]\geq1-\delta_j,
\qquad j=1,\ldots,J,
\label{eq:safety}
\end{equation}
in which $g_j$ encodes a hazard and $\delta_j$ a tolerated risk \citep{sui2015safe,gardner2014bayesian}. If no candidate satisfies \eqref{eq:safety}, the system abstains from proposing an experiment and requests a revised safe envelope, a lower-fidelity simulation, or review by a qualified engineer.

The demonstrator replaces this objective with a transparent surrogate that requires neither a learned safety model nor a mutual-information estimator. It uses a predeclared admissible candidate set $\Eadm$ and a finite committee $\{M_k\}_{k=1}^{K}$ with known Gaussian noise of standard deviation $\sigma$ and a uniform prior. After $t$ observations $\{(x_i,y_i)\}_{i=1}^{t}$, the posterior model probabilities and their entropy are
\begin{equation}
\begin{gathered}
p_t(M_k)=
\frac{\exp\!\left[-\frac{1}{2\sigma^{2}}\sum_{i=1}^{t}\left(y_i-M_k(x_i)\right)^2\right]}
{\sum_{l=1}^{K}\exp\!\left[-\frac{1}{2\sigma^{2}}\sum_{i=1}^{t}\left(y_i-M_l(x_i)\right)^2\right]},\\
H_t=-\sum_{k=1}^{K}p_t(M_k)\ln p_t(M_k),
\end{gathered}
\label{eq:committeeposterior}
\end{equation}
and the next experiment maximizes the posterior-weighted predictive disagreement per unit cost,
\begin{equation}
\begin{gathered}
U_{\mathrm{demo}}(e)=
\frac{1}{c(e)}
\sum_{k=1}^{K}p_t(M_k)
\left(M_k(e)-\overline{M}_t(e)\right)^2,\\
\overline{M}_t(e)=\sum_{k=1}^{K}p_t(M_k)\,M_k(e).
\end{gathered}
\label{eq:demoutility}
\end{equation}
This utility is the classical disagreement criterion for model discrimination and committee-based querying \citep{box1967discrimination,seung1992query}, and it should not be read as an implementation of \eqref{eq:active} or \eqref{eq:safety}. \Cref{alg:active} states the proposed policy in full, of which the demonstrator executes only the loop over a predeclared admissible set with the utility \eqref{eq:demoutility}.

\begin{algorithm}[H]
\SetKwInOut{KwIn}{Input}
\SetKwInOut{KwOut}{Output}
\KwIn{Posterior committee $\{M_k,p_t(M_k)\}_{k=1}^{K}$, candidate set $\E$, safety model, cost $c$}
\KwOut{Selected experiment $e^{\star}$ or abstention}
Filter $\E$ with the declared robust or chance restrictions \eqref{eq:safety} to obtain $\E_{\mathrm{safe}}$\;
\If{$\E_{\mathrm{safe}}=\varnothing$}{
  return abstention and the violated restrictions\;
}
\ForEach{$e\in\E_{\mathrm{safe}}$}{
  obtain predictive outcomes under each retained model\;
  estimate the expected reduction in model and regime uncertainty\;
  estimate the expected validity-boundary gain and observability\;
  normalize the combined utility by cost\;
}
Return the highest-utility experiment and its expected discriminating outcomes\;
\caption{Proposed safety-constrained active model-discrimination policy}
\label{alg:active}
\end{algorithm}

The accompanying reference implementation is written in Python with NumPy, SciPy, scikit-learn, Matplotlib, and SciencePlots \citep{harris2020array,virtanen2020scipy,pedregosa2011scikit,hunter2007matplotlib,SciencePlots2021}, and the three symbolic regressors are called through their Python interfaces. On a standard workstation, the demonstrator reproduces the synthetic study in a few minutes and the rough-pipe study in about a quarter of an hour, whereas fitting the Bingo and QLattice models of the remaining studies requires approximately ninety minutes. It fixes all random seeds, exports every scalar result, and writes the macros from which the numbers in this manuscript are typeset, so that text and computation cannot diverge. The implementation uses fixed polynomial bases, explicit breakpoint and linear-boundary searches, bootstrap resampling, finite-grid derivative checks, and a four-model committee for the synthetic study. For the experimental study it adds an exact multi-regime segmentation with a three-member local library, an implicit friction-factor solver, and a bootstrap committee for pool-based acquisition. It therefore demonstrates regime identification, uncertainty quantification, qualification, calibration, and active discrimination, but it does not execute the unrestricted symbolic posterior of \eqref{eq:posterior}.

Generative language models (OpenAI ChatGPT and Anthropic Claude) assisted with the development and refinement of this code, including the experimental-data studies and the baseline comparisons, and with language editing of the manuscript. The authors reviewed and tested the code, verified every reported result against the generated outputs, and take full responsibility for the content of the article. Appendix~\ref{app:mapping} records the implemented status of each architectural component, and the following section specifies the benchmarks on which the implemented subset is evaluated.

\section{Evaluation design: synthetic benchmarks, experimental data, and baselines}
\label{sec:experiments}

The experiments address seven restricted questions, each of which maps onto one implemented component of the loop and can be answered with the demonstrator. The first examines whether data-driven boundary estimation with fixed local bases improves shifted prediction relative to a single global polynomial, and whether it does so without inventing regimes that are absent. The second investigates whether a support- and uncertainty-based rule separates qualified from unqualified predictions. Regarding physical admissibility, the experiments assess how often competing model families violate declared positivity and monotonicity properties outside the sampled domain. The acquisition study evaluates whether disagreement-per-cost acquisition identifies the data-generating member of a finite committee faster than random acquisition, including the consequences of having no correct member. With respect to uncertainty calibration, the analysis investigates how closely plug-in Gaussian and split-conformal intervals follow nominal marginal coverage under an exchangeable split, and at what cost in interval width. Comparative benchmarking assesses how the regime-aware model compares with established symbolic-regression, sparse-regression, and nonparametric methods when all of them receive the same data. Finally, the experimental evaluation examines whether regime identification, qualification, calibration, and acquisition transfer from synthetic laws to experimental measurements, both where regimes are physically established and where they are not. Each synthetic question is examined first on a reference dataset that supplies the illustrative figures and then over independent redraws that supply the reported distributions.

The one-dimensional benchmark is a continuous law with a change of slope and curvature at $b^{\star}=0.15$,
\begin{equation}
y(x)=
\begin{cases}
1.40+0.90x+0.25x^2, & x<b^{\star},\\
y(b^{\star})+0.20(x-b^{\star})+1.35(x-b^{\star})^2,
& x\geq b^{\star},
\end{cases}
\label{eq:1dtrue}
\end{equation}
so that the slope drops from $0.975$ to $0.20$ and the quadratic coefficient rises from $0.25$ to $1.35$ at the transition. We draw $N=145$ inputs uniformly on $[-1,1]$ and add Gaussian noise of standard deviation $0.025$ to the responses, which is $1.3\%$ of the response range over the sampled interval. Evaluation uses a uniform 800-point grid on $[-1.30,1.30]$, in which $[-1,1]$ is the in-domain set and the two outer bands, containing 186 grid points, form the out-of-domain set. The global baseline is a fifth-degree polynomial, and the regime-aware demonstrator fits a quadratic on each side of a candidate breakpoint $b$ by least squares with a small ridge term for conditioning \citep{hoerl1970ridge}. The breakpoint is selected from 161 candidates between the 20th and 80th percentiles of the inputs by minimizing the Bayesian information criterion \citep{schwarz1978estimating,muggeo2003estimating},
\begin{equation}
\widehat b=\argmin_{b}\;\BIC(b),
\qquad
\BIC(b)=N\ln\!\frac{\RSS(b)}{N}+k\ln N,
\label{eq:bic}
\end{equation}
where $\RSS(b)$ is the residual sum of squares and $k=2(d+1)+1$ counts two degree-$d$ coefficient vectors and the breakpoint. 

Because the local degree is fixed in advance, this benchmark tests regime and coefficient identification rather than unrestricted symbolic-structure discovery. Boundary and predictive uncertainty are obtained from 150 case-resampling bootstrap refits, each of which repeats the breakpoint search, and the boundary interval is the 5th to 95th percentile of the refitted breakpoints \citep{efron1979bootstrap}. A grid point is qualified when it lies inside the sampled support, lies outside the bootstrap boundary interval, and has a bootstrap standard deviation $\sigma_{\mathrm{epi}}(x)$ no greater than $\tau_u$. The threshold $\tau_u$ is set to the 80th percentile of $\sigma_{\mathrm{epi}}$ over the sampled support, an operating choice that bounds the qualified share of the support at $80\%$ by construction.

Extending the one-dimensional construction, the two-dimensional benchmark introduces a linear transition surface and a response that is discontinuous across it, which is a more severe form of structural mismatch for a global model. Ground-truth evaluation is performed on a $181\times181$ grid over $[-1.18,1.18]^2$, while the $N=320$ training inputs are drawn uniformly from $[-0.86,0.86]^2$ and the responses carry Gaussian noise of standard deviation $0.028$. Expressed in their respective forms, the true boundary and the normalized normal form used by the search are
\begin{equation}
h^{\star}(u,v)=u+0.45v-0.10=0,
\qquad
h_{\theta,\rho}(u,v)=u\cos\theta+v\sin\theta-\rho,
\label{eq:normalform}
\end{equation}
so the truth corresponds to
\begin{equation}
\theta^{\star}=\arctan(0.45)=24.23^{\circ},
\qquad
\rho^{\star}=\frac{0.10}{\sqrt{1+0.45^2}}=0.091.
\label{eq:trueboundaryparameters}
\end{equation}
The two local laws, active for $h^{\star}<0$ and $h^{\star}\geq0$ respectively, are
\begin{equation}
\begin{aligned}
f_1(u,v)&=1.20+0.70u+0.25v+0.18uv,\\
f_2(u,v)&=1.34+0.35u+0.55v+0.32u^2+0.12uv,
\end{aligned}
\label{eq:2dtrue}
\end{equation}
which creates a case in which one smooth global expression is structurally mismatched while still appearing plausible over noisy central data. To account for this mismatch, the restricted regime-aware model fits the declared basis $[1,u,v,uv,u^2]$ on each side and selects $(\theta,\rho)$ by \eqref{eq:bic} with $k=12$. Boundary estimation involves a search that covers 73 orientations in $[0,\pi)$ and 61 offsets in $[-0.30,0.30]$, giving resolutions of $2.47^{\circ}$ and $0.01$, and requires at least 35 observations per regime. Comparative evaluation includes three baselines: a global fifth-degree bivariate polynomial with 21 coefficients, a random forest of 260 trees \citep{breiman2001random}, and an unrestricted segmented model that fits a full fourth-degree polynomial on each side of the same inferred boundary. In-domain coverage is defined by the mask $|u|\leq0.86$ and $|v|\leq0.86$, and the remaining $15{,}600$ grid points, or $47.6\%$ of the grid, are out of domain and surround the training support on all four sides.

Two illustrative properties are evaluated after fitting, namely positivity, $f(u,v)>0$, and monotonicity in the process coordinate, $\partial f/\partial u\geq0$. Polynomial derivatives are evaluated analytically, while the derivative of the piecewise-constant random forest is approximated by central differences on the evaluation grid. The fitting routine does not impose these inequalities, so a zero violation rate is evidence only of \status{passed\_on\_grid} over the sampled points and not of a continuous-domain guarantee. Regime confidence is computed from the candidate boundaries whose criterion lies within ten units of the minimum, weighted as approximate posterior model probabilities \citep{kass1995bayes,burnham2002model},
\begin{equation}
\begin{gathered}
\pi(\bm{x})=\max\{\nu(\bm{x}),1-\nu(\bm{x})\},
\qquad
\nu(\bm{x})=\sum_{c\in\mathcal{A}}w_c\,\ind\!\left[h_c(\bm{x})\geq0\right],\\
w_c\propto\exp\!\left[-\tfrac12\left(\BIC_c-\BIC_{\min}\right)\right],
\end{gathered}
\label{eq:regimeconfidence}
\end{equation}
where $\mathcal{A}$ is the retained candidate set and the weights sum to one. A grid point is qualified when $\pi\geq0.80$, when its distance to the nearest training input does not exceed the 95th percentile of the in-domain distances, and when both sampled properties hold. Predictions outside the resulting set remain computable, but the Passport records them as unqualified and reports which of the three criteria caused the abstention.

Having specified the regression benchmarks, we turn to the sequential-design benchmark, which isolates the acquisition rule from the fitting problem. The committee contains four candidate equations on the predeclared admissible interval $x\in[-0.9,0.9]$,
\begin{equation}
\begin{aligned}
M_0(x)&=1+0.50x+0.80x^2, & M_1(x)&=M_0(x)+0.18x^4,\\
M_2(x)&=M_0(x)-0.18x^4, & M_3(x)&=M_0(x)+0.12x^3,
\end{aligned}
\label{eq:committee}
\end{equation}
of which $M_0$ generates observations with Gaussian noise of standard deviation $\sigma=0.055$. Every run begins with measurements at $x\in\{-0.08,0,0.08\}$, where the candidates differ by less than $10^{-4}$ and the posterior \eqref{eq:committeeposterior} is therefore nearly uniform. The active rule maximizes \eqref{eq:demoutility} over a 121-point candidate grid with cost $c(x)=1+0.35|x|$ and excludes points within $0.035$ of an existing observation, while random design samples the same admissible grid uniformly. We conduct 200 independent replicates of 12 sequential experiments and report the first-passage time
\begin{equation}
T_{0.95}=\inf\left\{t:p_t(M_0)\geq0.95\right\},
\label{eq:firstpassage}
\end{equation}
with runs that do not cross by experiment 12 treated as right-censored \citep{kaplan1958nonparametric}. Because a noisy posterior can cross the threshold and subsequently fall below it, we also report a sustained criterion that requires three consecutive updates above $0.95$. A complementary study examines committee misspecification by generating data from $M_0(x)-0.12x^3$, the mirror image of $M_3$ and hence a law that no member represents. After the final update, the most probable member $M_{\hat k}$ is subjected to the residual adequacy test
\begin{equation}
Q=\frac{1}{\sigma^{2}}\sum_{i=1}^{n}\left(y_i-M_{\hat k}(x_i)\right)^2>\chi^{2}_{n,0.95},
\label{eq:adequacy}
\end{equation}
with $n=15$ observations and critical value $\chi^{2}_{15,0.95}=25.00$, and a well-specified control measures its false-alarm rate.

The calibration benchmark then assesses interval validity on an exchangeable split of the one-dimensional law with noise standard deviation $0.055$. The reference dataset is divided into 110 fitting, 260 calibration, and $10{,}000$ test observations, all sampled independently from the same input and noise distributions. On this dataset, a plug-in Gaussian interval for the global polynomial, $\widehat f(x)\pm z_{1-\alpha/2}\,\widehat\sigma$ with $\widehat\sigma^{2}=\RSS/(N-p)$ and $p$ fitted parameters, is compared with the split-conformal interval \eqref{eq:conformalinterval} for the two-regime model. Because that comparison changes the predictor and the interval rule simultaneously, a factorized study crosses both predictors with both rules over 200 redraws, each with 4000 test observations. Coverage is evaluated at nine nominal levels from $0.50$ to $0.99$, and sharpness is summarized by the interval half-width at the $90\%$ level. This benchmark assesses marginal calibration within the sampled distribution, and it does not address the validity of conformal intervals under extrapolation or regime shift.

Replication and control studies complete the design, because they determine how far the reference-seed results generalize and under which conditions the regime-aware model should not be preferred. The one-dimensional benchmark is redrawn 200 times and the two-dimensional benchmark 100 times from independent child seeds, with every model refitted on each redraw and 100 bootstrap refits used for the one-dimensional boundary interval. A regime-contrast family then interpolates between a law with no second regime and the benchmark law,
\begin{equation}
y_{\lambda}(x)=
\begin{cases}
1.40+0.90x+0.25x^2, & x<b^{\star},\\
y(b^{\star})+\left(0.975-0.775\lambda\right)(x-b^{\star}) & \\
\quad{}+\left(0.25+1.10\lambda\right)(x-b^{\star})^2,
& x\geq b^{\star},
\end{cases}
\label{eq:contrast}
\end{equation}
so that $\lambda=0$ continues the left quadratic across $b^{\star}$ and $\lambda=1$ recovers \eqref{eq:1dtrue}. For each of nine contrasts and 200 redraws, the two-regime model is preferred when $\Delta\BIC=\BIC_{1}-\BIC_{2}$ exceeds a threshold of $0$, $6$, or $10$, where $\BIC_{1}$ refers to a single quadratic. The larger thresholds correspond to strong and very strong evidence on the conventional scale \citep{kass1995bayes}, and they partly compensate for the nonregular breakpoint parameter, which is unidentified when no transition exists \citep{davies1987hypothesis,bai1998estimating}. A smooth-transition sweep finally replaces the hard switch at $\lambda=1$ by the logistic blend
\begin{equation}
y_{w}(x)=\left[1-s_w(x)\right]y_{\mathrm{L}}(x)+s_w(x)\,y_{\mathrm{R}}(x),
\qquad
s_w(x)=\frac{1}{1+\exp\!\left[-(x-b^{\star})/w\right]},
\label{eq:smooth}
\end{equation}
where $y_{\mathrm{L}}$ and $y_{\mathrm{R}}$ are the two branches of \eqref{eq:1dtrue} extended to the whole axis and $w$ is the transition width.

The experimental study uses Nikuradse's measurements of turbulent water flow in pipes roughened with uniform sand grains, which remain a reference dataset for rough-wall turbulence and for equation discovery \citep{nikuradse1950laws,goldenfeld2006roughness,gioia2006turbulent,reichardt2020bayesian}. The 362 observations, taken from the Penn Machine Learning Benchmarks archive \citep{olson2017pmlb}, give the Darcy friction factor $\lambda$ for six relative roughnesses $r/k\in\{15,30.6,60,126,252,507\}$, where $r$ is the pipe radius and $k$ the grain size. The Reynolds number $\Rey$ ranges from $10^{3.63}$ to $10^{6.01}$, so the six pipes together cover roughness Reynolds numbers $v_{*}k/\nu$ from $10^{-0.12}$ to $10^{3.47}$. Dimensional analysis in the sense of \cref{subsec:grammar} leads to the Prandtl similarity coordinates
\begin{equation}
\xi=\log_{10}\frac{v_{*}k}{\nu}
=\log_{10}\!\left[\frac{\Rey\sqrt{\lambda/32}}{r/k}\right],
\qquad
\eta=\frac{1}{\sqrt{\lambda}}-2\log_{10}\frac{r}{k},
\label{eq:collapse}
\end{equation}
in which $v_{*}$ is the friction velocity, $\nu$ the kinematic viscosity, and $\xi$ the logarithm of the roughness Reynolds number \citep{nikuradse1950laws,schlichting2017boundary}. In these coordinates the classical description comprises a hydraulically smooth law, a fully rough law, and an intermediate transition, with the two limits given by
\begin{equation}
\eta_{\mathrm{smooth}}(\xi)=2\xi+2\log_{10}\!\sqrt{32}-0.8\approx0.705+2\xi,
\qquad
\eta_{\mathrm{rough}}=1.74,
\label{eq:classicallaws}
\end{equation}
where the first expression is the Prandtl--von K\'arm\'an smooth-pipe law rewritten in the similarity variables. The Colebrook--White correlation, which underlies engineering friction charts \citep{colebrook1937experiments,colebrook1939turbulent,moody1944friction}, interpolates monotonically between the two limits as
\begin{equation}
\eta_{\mathrm{CW}}(\xi)=-2\log_{10}\!\left[\frac{1}{7.4}+\frac{2.51}{\sqrt{32}\,10^{\xi}}\right],
\label{eq:colebrook}
\end{equation}
and it serves here as a zero-parameter reference. Both coordinates are dimensionless groups, so every candidate law in $\xi$ satisfies the type rules \eqref{eq:dimensionrules} by construction, and no further unit check is required during the search.

The regime-aware model for these data generalizes the two-regime search to an unknown number of regimes and to a small typed library within each regime. With breakpoints $-\infty=b_0<b_1<\cdots<b_{R-1}<b_R=\infty$, the law is
\begin{equation}
\widehat\eta(\xi)=\sum_{r=1}^{R}\ind\!\left[b_{r-1}\leq\xi<b_r\right]
\sum_{p=0}^{d_r}\beta_{rp}\,\xi^{p},
\qquad d_r\in\{0,1,2\},
\label{eq:multiregime}
\end{equation}
so that each regime selects a constant, a linear, or a quadratic local law. For fixed $R$, the breakpoints and degrees that minimize \eqref{eq:bic} with $k=\sum_{r}(d_r+1)+R-1$ are obtained exactly by dynamic programming over contiguous segments of at least 15 observations \citep{auger1989algorithms,bai1998estimating}. Regimes are then added one at a time for as long as each addition lowers the criterion by more than ten units, which is the strict threshold of the detection study. Uncertainty is quantified by 500 case-resampling refits, each of which repeats from the beginning the complete selection of $R$, the degrees, and the breakpoints. Qualification follows the one-dimensional rule stated above, with the interval of each breakpoint computed from the nearest breakpoint of every refitted law. Because $\xi$ contains the response, a friction factor is predicted from $(\Rey,r/k)$ by solving the implicit relation
\begin{equation}
\frac{1}{\sqrt{\widehat\lambda}}
=2\log_{10}\frac{r}{k}
+\widehat\eta\!\left(\xi\big(\widehat\lambda;\Rey,r/k\big)\right)
\label{eq:implicit}
\end{equation}
by bracketing on a logarithmic grid of 500 values of $\lambda$, and the same solver is applied to every model fitted in the similarity coordinates.

Four validation protocols separate interpolation from the forms of transfer that matter in engineering use, and each is run in two coordinate systems. Fivefold cross-validation measures in-distribution accuracy, and leave-one-pipe-out validation predicts all observations of one relative roughness from the other five, which is the single-factor analog of a held-out specimen or machine. A high-Reynolds protocol trains on $\Rey\leq10^{5.5}$ and tests on the 90 observations above that value. A fully rough protocol trains on $\xi\leq2.8$ and tests on the 22 observations beyond it, which lie outside the fitted range of the similarity coordinate. The protocols are applied in the similarity coordinates \eqref{eq:collapse} and in the raw coordinates $(\log_{10}\Rey,\log_{10}(r/k))\mapsto\log_{10}\lambda$, where the regime-aware model is the two-regime linear-boundary demonstrator of the synthetic study. 

The external baselines are led by Operon, a genetic-programming symbolic regressor with nonlinear least-squares coefficient optimization that ranks among the most accurate methods in community benchmarks \citep{burlacu2020operon,kommenda2020parameter,la2021contemporary}. Two further symbolic-regression systems represent different search principles and were developed outside the benchmark community. Bingo is a genetic-programming framework with local coefficient optimization that originated in engineering model discovery \citep{randall2022bingo}, and the QLattice performs a probabilistic search over expression graphs \citep{brolos2021approach}. For the symbolic-regression configurations, Operon uses a population of 1000, 200 generations, a maximum expression length of 40, and a function set of arithmetic operations, the analytic quotient, squares, exponentials, and hyperbolic tangents, and its error is the median over five seeds. Bingo uses a population of 300, a stack size of 32, and $3\times10^{5}$ fitness evaluations, and the QLattice uses five epochs with a maximum complexity of 12, each with a single seed because of their cost. Beyond the symbolic-regression systems, the comparative baselines include sequentially thresholded sparse regression on a monomial library, with the threshold selected by the information criterion \citep{brunton2016discovering}. Gaussian-process regression with an anisotropic squared-exponential kernel \citep{rasmussen2006gaussian}, the random forest, and the global fifth-degree polynomial of the synthetic study complete the set. To ensure consistency across the comparative evaluation, all settings are fixed in advance, and no method, including the regime-aware model, is tuned on the test folds or selected on the basis of its test error. Accuracy is reported as the mean absolute percentage error of the friction factor,
\begin{equation}
\MAPE=\frac{100}{n}\sum_{i=1}^{n}\frac{\big|\widehat\lambda_i-\lambda_i\big|}{\lambda_i},
\label{eq:mape}
\end{equation}
pooled over the test observations of each protocol.

Three further experimental datasets test whether the findings depend on a single set of measurements, and they are chosen to differ in how sharply their regimes are defined. The first comprises 59 friction factors $f$ for smooth pipes from the Oregon facility, which span laminar, transitional, and turbulent flow at Reynolds numbers from $11$ to $10^{6}$ \citep{swanson2002pipe,mckeon2004friction,bell2016fluids}. It is analyzed as $\eta=\log_{10}f$ against $\xi=\log_{10}\Rey$, with the laminar law $f=64/\Rey$ as an exact reference, under fivefold cross-validation and under extrapolation from $\Rey\leq10^{5}$ to the 8 observations above that value. Extending the evaluation to ship hydrodynamics, the second dataset comprises the residuary resistance per unit displacement weight, $R_r$, of 22 hulls of the Delft systematic yacht series at 14 Froude numbers $\Fn$, which gives 308 observations \citep{gerritsma1981geometry,gerritsma2013yacht}. It is analyzed as $\log_{10}R_r$ against $\Fn$, with hull-grouped elevenfold validation as the specimen-transfer protocol and with extrapolation from $\Fn\leq0.375$ to the 66 observations above. Drawn from the application domain of \cref{sec:am}, the final dataset comprises 758 single-track melt-pool depths $d$ for three alloys processed by laser powder-bed fusion, compiled from 33 literature sources \citep{akbari2022meltpoolnet}. Its typed coordinates are the normalized enthalpy and the normalized depth \citep{hann2011simple,king2014observation,rubenchik2018scaling},
\begin{equation}
\xi=\log_{10}\frac{\Delta H}{h_s}
=\log_{10}\!\left[\frac{AP}{\pi\rho c_pT_m\sqrt{\alpha v\sigma^{3}}}\right],
\qquad
\eta=\log_{10}\frac{d}{\sigma},
\label{eq:enthalpy}
\end{equation}
where $A$ is the absorptivity, $P$ the laser power, $v$ the scan speed, $\sigma$ the beam radius, $\rho$ the density, $c_p$ the specific heat, $T_m$ the melting temperature, and $\alpha$ the thermal diffusivity. 

The retained records are laser-melted tracks with complete properties, for alloys with at least 50 tracks and with $\Delta H/h_s\leq250$, a bound that removes 8 tracks with physically implausible values. The corresponding protocols hold out each alloy in turn and, in eight grouped folds, the literature sources, which are the retrospective analogs of the material and machine holdouts of \cref{sec:am}. For the yacht and melt-pool data, every baseline is also given all recorded inputs, namely the five hull-form coefficients with the Froude number, and the logarithms of the eight process and material variables. In these three studies each regime contains at least $\max(5,\lceil n/25\rceil)$ training observations, and the error measure is \eqref{eq:mape} applied to $f$ and to $R_r$. The median absolute percentage error is reported for the melt-pool depth, because the scatter of that compilation is heavy-tailed and a few tracks would dominate a mean.

Three further analyses carry the remaining components of the loop to the experimental data, and a fourth returns the external baselines to the synthetic benchmarks. For the rough-pipe data, qualification is assessed under leave-one-pipe-out validation by computing the qualified set from the five training pipes alone, with 200 bootstrap refits per fold, and by comparing the held-out errors inside and outside that set. Split-conformal coverage at the $90\%$ level is evaluated over 500 exchangeable splits into fitting, calibration, and test subsets in the ratio $2{:}1{:}1$. It is also evaluated under pipe shift, where 50 random divisions of the five training pipes supply the fitting and calibration subsets and coverage is measured on the held-out pipe. Sequential acquisition is examined in a pool-based setting \citep{settles2009active}, in which each of 200 runs reserves $30\%$ of the observations for testing, starts from 16 random measurements, and adds 4 per step up to 80. The disagreement rule selects the pool points with the largest predictive variance across a committee of 16 bootstrap refits \citep{abe1998query}, subject to a minimum spacing of $0.05$ in $\xi$ within a batch. It is compared with random selection and with a greedy maximin space-filling design, which represents conventional practice when no model is available. The external baselines are finally applied, with unchanged settings, to 30 independent redraws of each synthetic benchmark and scored on the same evaluation grids as the internal comparison.

All benchmarks share one set of metrics and one statistical protocol, which are defined here once so that the results can be compared across studies. For the synthetic laws, prediction error is the root-mean-square error against the noiseless law on the deterministic grid,
\begin{equation}
\RMSE=
\sqrt{\frac{1}{n}\sum_{i=1}^{n}
\left(y(\bm{x}_i)-\widehat y(\bm{x}_i)\right)^2},
\label{eq:rmse}
\end{equation}
reported separately for the in-domain and out-of-domain subsets, and the sampled out-of-domain violation rate is
\begin{equation}
V_{\OOD}=\frac{100}{|\mathcal{G}_{\OOD}|}
\sum_{\bm{x}\in\mathcal{G}_{\OOD}}
\ind\!\left[
\widehat f(\bm{x})\leq0
\;\lor\;
\frac{\partial\widehat f}{\partial u}(\bm{x})<0
\right].
\label{eq:oodviolation}
\end{equation}
Calibration is summarized by empirical coverage and by the mean absolute difference between empirical and nominal coverage over the nine levels, and sequential design by posterior entropy, the final probability of $M_0$, and the crossing statistics. Model size is reported as the number of fitted parameters, which is $d+1$ for a global degree-$d$ polynomial and $2(d+1)+1$ for its two-regime counterpart, and is not proposed as a universal description-length criterion. Replicated quantities are reported as medians with interquartile ranges, and paired comparisons as the percentage of redraws in which one method attains the lower error. Every number is produced by three scripts from the root seed 20260723 and imported through generated macros, so that the text cannot diverge from the computation. The study as a whole remains a controlled investigation of mechanisms on two synthetic laws and four experimental datasets, and it is not a large-scale performance benchmark.

\section{Results and discussion}
\label{sec:results}

The results follow the order of the research questions, from the synthetic benchmarks to the external baselines and the experimental data, and each quantitative finding is interpreted where it is reported. Concluding the discussion, the implications of these findings are examined with the scope boundaries within which the evidence should be read. Reference-seed values describe the single dataset shown in the figures, whereas medians and interquartile ranges describe the independent redraws defined in \cref{sec:experiments}.

\subsection{One-dimensional regime identification, qualification, and detection limits}
\label{subsec:results1d}

\begin{figure}[H]
\centering
\includegraphics[width=\textwidth]{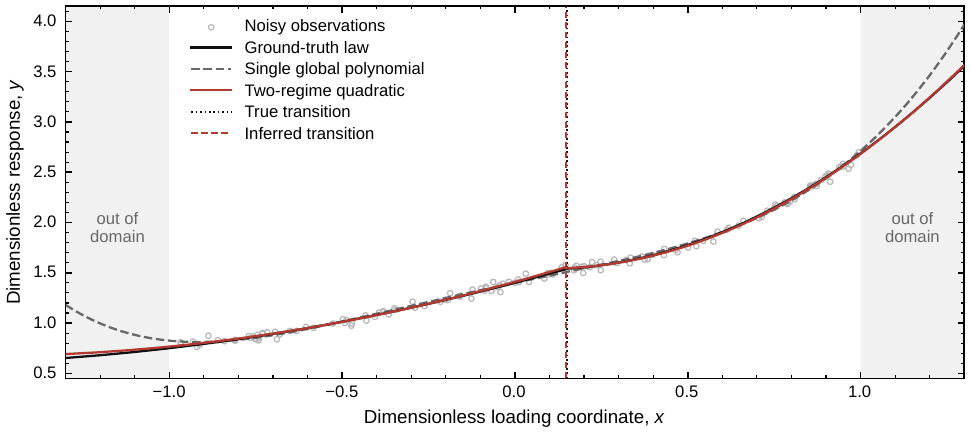}
\caption{One-dimensional benchmark on the reference dataset. The shaded bands mark the out-of-domain regions $|x|>1$, in which no observation was drawn. The global polynomial departs from the ground-truth law in both bands, whereas the two-regime quadratic remains close to it, and the inferred transition nearly coincides with the true one}
\label{fig:one_d}
\end{figure}

Utilizing the reference dataset, the study illustrates the mechanism by which a regime-aware model improves prediction under covariate shift, before the replicated study establishes the typical magnitude of the effect. \Cref{fig:one_d} compares the fifth-degree global polynomial with the two-regime quadratic on the sampled interval and in the two out-of-domain bands that flank it. Although the global polynomial follows the central observations, it smooths the change of slope at the transition, and its high-order terms dominate once the input leaves the sampled interval. In contrast, the two-regime model estimates the transition as $\widehat b=0.147$, which is an absolute error of 0.003 from the true location, with a 90\% bootstrap interval of $[0.097,0.180]$. Its in-domain RMSE is 0.0068 against 0.0180 for the global fit, a reduction of 62.3\%, and its out-of-domain RMSE is 0.0197 against 0.2528, a reduction of 92.2\%. Of particular significance is the larger out-of-domain gain, which shows that the benefit arises chiefly from extrapolating a correctly specified local law rather than from a closer interpolation of the data.

\begin{figure}[H]
\centering
\includegraphics[width=\textwidth]{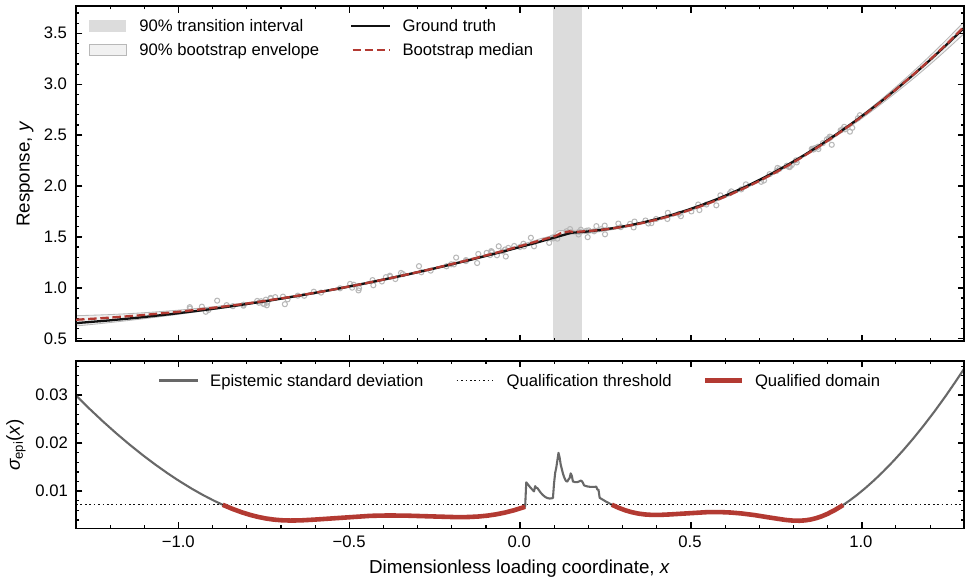}
\caption{One-dimensional qualification on the reference dataset. The upper panel shows the bootstrap median and envelope together with the 90\% interval for the transition location. The lower panel shows the bootstrap epistemic standard deviation, the qualification threshold, and the resulting qualified domain in red}
\label{fig:validity1d}
\end{figure}

Accurate prediction on a test grid does not by itself indicate where the fitted law may be used with confidence, and supplying that indication is the purpose of the qualification rule. \Cref{fig:validity1d} separates the bootstrap uncertainty of the prediction, shown in the upper panel, from the binary qualification decision that the lower panel derives from it. Across the interior of each regime, the epistemic standard deviation stays below the threshold $\tau_u=0.0072$ and exceeds it in two distinct places. Within the transition interval, the epistemic standard deviation rises to 0.0180, where bootstrap refits assign points to different local laws, and to 0.0355 at the edge of the evaluation grid, where the quadratics are extrapolated. Covering 60.2\% of the plotting grid, or 79.9\% of the sampled support, the qualified set excludes the transition interval of width 0.083 together with the support margins. As opposed to being labeled physically invalid, the excluded region is recorded as unsupported by the present evidence, so that transition uncertainty and support-edge uncertainty are communicated as separate reasons for abstention.

Whether these observations hold beyond one dataset is addressed by the replicated study, whose prediction errors are collected in \cref{tab:replication} for both benchmarks. Over 200 redraws, the median out-of-domain RMSE falls from 0.1995 for the global polynomial to 0.0158 for the two-regime model, a reduction of 92.1\%. The two-regime model attains the lower out-of-domain error in 100.0\% of the redraws, and its interquartile range does not overlap that of the global fit. Boundary estimation is less favorable than the reference seed suggests, because the median absolute boundary error is 0.037 with an interquartile range of $[0.021,0.057]$, more than ten times the reference value. Nevertheless, the 90\% bootstrap interval reflects this variability, since it has a median width of 0.141 and contains the true transition in 94.5\% of the redraws. Combining a weakly localized breakpoint with a stable extrapolation error indicates that out-of-domain accuracy is governed by the local coefficients, which are well determined away from the transition, rather than by the precise breakpoint.

\begin{table}[H]
\centering
\caption{Prediction error against the noiseless law. Reference columns give the single dataset shown in the figures; replicated columns give the median and interquartile range over 200 one-dimensional and 100 two-dimensional redraws}
\label{tab:replication}
\small
\begin{adjustbox}{max width=\textwidth}
\begin{tabular}{@{}lcccc@{}}
\toprule
 & \multicolumn{2}{c}{In-domain RMSE} & \multicolumn{2}{c}{Out-of-domain RMSE} \\
\cmidrule(lr){2-3}\cmidrule(l){4-5}
Method & Reference & Median [IQR] & Reference & Median [IQR] \\
\midrule
\multicolumn{5}{@{}l}{\emph{One-dimensional law}} \\
Global degree-5 polynomial & 0.0180 & 0.0153 [0.0149, 0.0159] & 0.2528 & 0.1995 [0.1764, 0.2266] \\
Two-regime quadratic & 0.0068 & 0.0059 [0.0048, 0.0074] & 0.0197 & 0.0158 [0.0100, 0.0216] \\
\midrule
\multicolumn{5}{@{}l}{\emph{Two-dimensional law}} \\
Global degree-5 polynomial & 0.0460 & 0.0464 [0.0457, 0.0472] & 0.3495 & 0.3111 [0.2758, 0.3310] \\
Random forest & 0.0615 & 0.0664 [0.0642, 0.0703] & 0.2664 & 0.2743 [0.2666, 0.2877] \\
Unrestricted segmented polynomial & 0.0240 & 0.0182 [0.0172, 0.0250] & 0.0989 & 0.0946 [0.0788, 0.1175] \\
Restricted regime-aware polynomial & 0.0238 & 0.0159 [0.0153, 0.0244] & 0.0467 & 0.0279 [0.0251, 0.0371] \\
\bottomrule
\end{tabular}
\end{adjustbox}
\end{table}

\begin{figure}[H]
\centering
\includegraphics{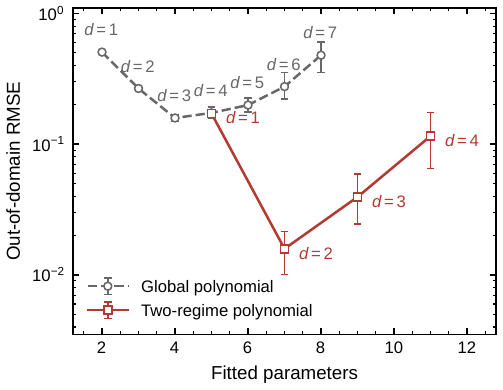}
\caption{Out-of-domain RMSE against the number of fitted parameters for global and two-regime polynomials of degree $d$. Markers show medians and bars show interquartile ranges over 200 redraws of the one-dimensional benchmark}
\label{fig:pareto}
\end{figure}

Relating prediction error to the number of fitted parameters clarifies the source of the improvements, since a larger model could in principle account for the gain. \Cref{fig:pareto} reports the replicated out-of-domain RMSE of global polynomials of degree one to seven and of two-regime polynomials of degree one to four. Among the global models, the cubic performs best, attaining a median error of 0.1588 with four parameters, and raising the degree further increases the error because higher-order terms amplify extrapolation. In contrast, the two-regime quadratic reaches 0.0158 with seven parameters, a factor of 10.0 below the best global model, whereas the two-regime quartic deteriorates to 0.1155 with eleven. The gain is therefore attributable to the regime structure combined with a parsimonious local basis, and not to the number of fitted parameters as such. This pattern supports allocating model complexity to regime structure before polynomial order whenever the underlying law changes form within the operating range of interest.

Because the benchmark law contains a transition by construction, a complementary control must establish that the procedure does not introduce regimes that are absent. \Cref{tab:detection} reports, for the contrast family \eqref{eq:contrast}, how often the two-regime model is preferred to a single quadratic under three evidence thresholds. With no second regime ($\lambda=0$), the median $\Delta\BIC$ is negative and the two-regime model is selected in 1.0\%, 0.5\%, and 0.0\% of the redraws for thresholds of $0$, $6$, and $10$. The largest $\Delta\BIC$ observed under the null is 6.0, which the strict threshold excludes, and this conservatism follows from the penalty of $4\ln145\approx19.9$ on the four additional parameters. Detection then rises steeply with contrast: at $\lambda=0.20$ the three rules select two regimes in 75.5\%, 54.5\%, and 40.0\% of the redraws, and at $\lambda=0.30$ the strict rule does so in 95.5\%. The procedure thus resolves transitions whose slope change exceeds about $0.23$ at this noise level and sample size, and it merges weaker transitions into a single law, which is the appropriate default when the evidence for a boundary is insufficient.

\begin{table}[H]
\centering
\caption{Regime detection for the contrast family \eqref{eq:contrast} over 200 redraws per contrast. Columns give the changes in slope and quadratic coefficient at the transition, the median $\Delta\BIC$ in favor of two regimes, the percentage of redraws in which two regimes are selected under each threshold, and the median absolute boundary error}
\label{tab:detection}
\small
\begin{adjustbox}{max width=\textwidth}
\begin{tabular}{@{}cccccccc@{}}
\toprule
 & Slope & Quadratic & Median & \multicolumn{3}{c}{Two regimes selected (\%)} & Boundary \\
\cmidrule(lr){5-7}
$\lambda$ & change & change & $\Delta\BIC$ & $\Delta\BIC>0$ & $\Delta\BIC>6$ & $\Delta\BIC>10$ & error \\
\midrule
0.00 & 0.000 & 0.000 & $-12.4$ & 1.0 & 0.5 & 0.0 & 0.338 \\
0.05 & 0.039 & 0.055 & $-11.3$ & 0.5 & 0.5 & 0.0 & 0.312 \\
0.10 & 0.077 & 0.110 & $-6.9$ & 13.5 & 2.5 & 1.0 & 0.244 \\
0.15 & 0.116 & 0.165 & $-1.0$ & 46.5 & 18.0 & 10.5 & 0.205 \\
0.20 & 0.155 & 0.220 & $6.8$ & 75.5 & 54.5 & 40.0 & 0.156 \\
0.30 & 0.232 & 0.330 & $31.0$ & 99.5 & 98.0 & 95.5 & 0.108 \\
0.50 & 0.387 & 0.550 & $86.0$ & 100.0 & 100.0 & 100.0 & 0.068 \\
0.75 & 0.581 & 0.825 & $157.6$ & 100.0 & 100.0 & 100.0 & 0.050 \\
1.00 & 0.775 & 1.100 & $218.5$ & 100.0 & 100.0 & 100.0 & 0.038 \\
\bottomrule
\end{tabular}
\end{adjustbox}
\end{table}

\begin{figure}[H]
\centering
\includegraphics[width=\textwidth]{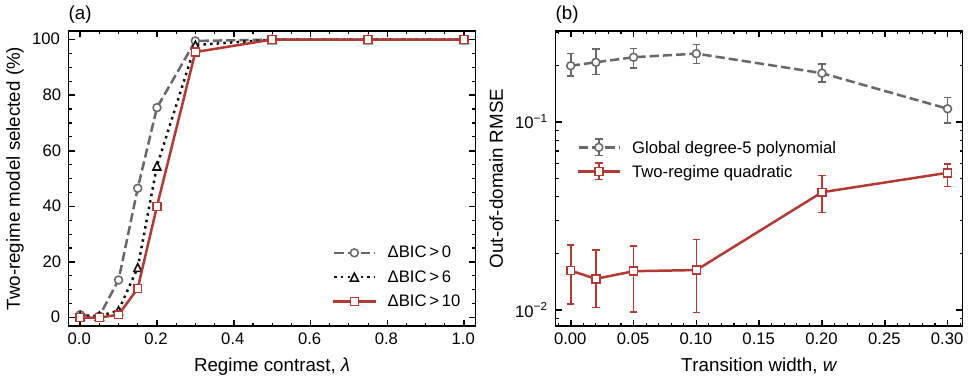}
\caption{Detection limits of the two-regime model. (a) Percentage of redraws in which two regimes are preferred to a single quadratic, as a function of regime contrast and evidence threshold. (b) Median out-of-domain RMSE, with interquartile ranges, as the hard transition is replaced by a logistic blend of width $w$}
\label{fig:detection}
\end{figure}

The same control family indicates how the hard-switch representation behaves when the physical transition is gradual rather than abrupt, as is common for mechanisms that activate progressively. \Cref{fig:detection} shows the selection curves of \cref{tab:detection} beside the out-of-domain error obtained when the switch is replaced by the logistic blend \eqref{eq:smooth}. For transition widths up to $w=0.10$, the two-regime model retains a median out-of-domain RMSE of 0.0163, indistinguishable from the sharp-transition value of 0.0162. Subsequently, the error then increases to 0.0423 at $w=0.20$ and to 0.0536 at $w=0.30$, a factor of 3.3 above the sharp case, while the median boundary error grows from 0.043 to 0.184 as the transition ceases to be localized. The global polynomial improves only at the largest widths, from 0.2309 at $w=0.10$ to 0.1175 at $w=0.30$, because a smoother law is better approximated by one expression. Nevertheless, the two-regime model nonetheless remains more accurate by a factor of 2.2 at the largest width considered, and a soft gate of the form \eqref{eq:mixture} is the natural extension when the transition spans a substantial fraction of the support.

\subsection{Two-dimensional regime identification, admissibility, and qualification}
\label{subsec:results2d}

\begin{figure}[H]
\centering
\includegraphics[width=\textwidth]{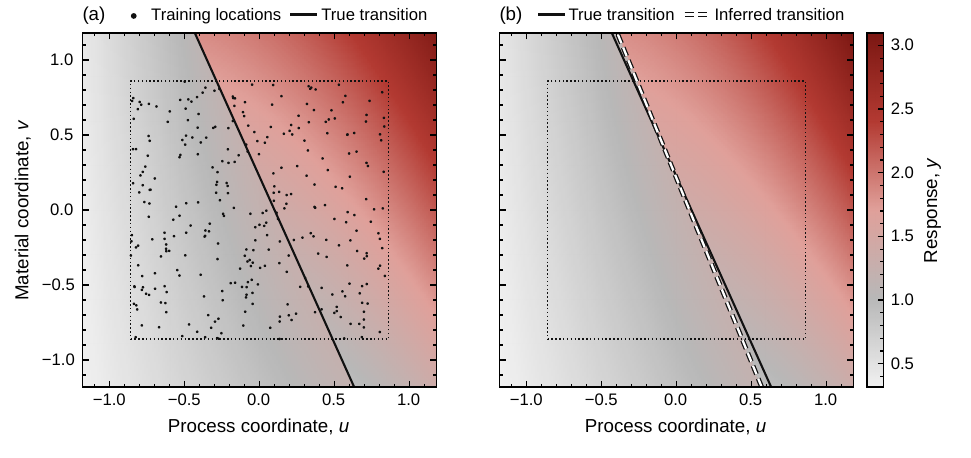}
\caption{Two-dimensional benchmark on the reference dataset. (a) Ground-truth piecewise law with the training locations. (b) Fitted local laws with the true and inferred transitions. The dotted square marks the training support $[-0.86,0.86]^2$, outside which all predictions are extrapolations}
\label{fig:surfaces}
\end{figure}

The two-dimensional benchmark tests whether these findings carry over to a transition surface, to a discontinuous response, and to a comparison with flexible nonparametric and unrestricted baselines. \Cref{fig:surfaces} displays the ground-truth law beside the fitted local laws on a common color scale, with the training support outlined so that interpolation and extrapolation regions can be distinguished directly. On the reference dataset, the inferred boundary orientation is $22.19^{\circ}$ against the true $24.23^{\circ}$ and the inferred offset is 0.080 against 0.091, so both errors lie within about one step of the search grid. Over 100 redraws, the median absolute errors are $0.43^{\circ}$ and 0.009, which shows that the boundary is recovered to the resolution of the candidate set. The restricted model attains a reference in-domain RMSE of 0.0238, compared with 0.0460 for the global polynomial, 0.0615 for the random forest, and 0.0240 for the unrestricted segmented polynomial. In the out-of-domain margin the corresponding values are 0.0467, 0.3495, 0.2664, and 0.0989, which amounts to reductions of 86.6\% relative to the global polynomial and 52.7\% relative to the unrestricted segmented model.

\begin{figure}[H]
\centering
\includegraphics[width=\textwidth]{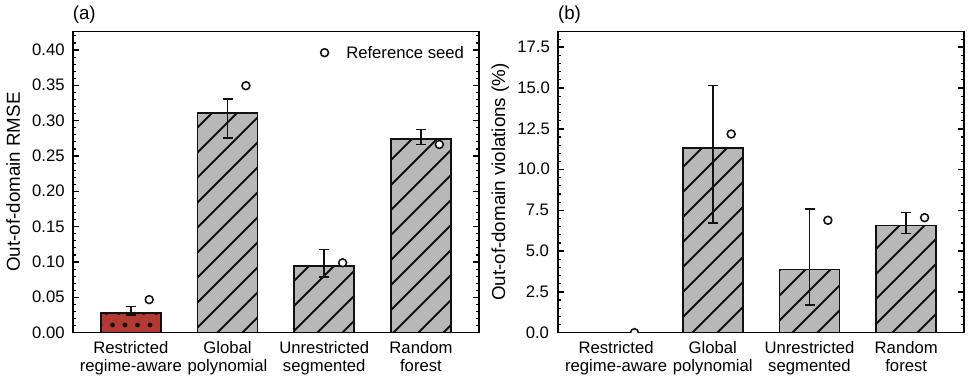}
\caption{Model-family comparison on the two-dimensional out-of-domain subset. (a) Out-of-domain RMSE. (b) Sampled positivity-or-monotonicity violation rate. Bars show medians and whiskers show interquartile ranges over 100 redraws; open circles mark the reference dataset}
\label{fig:families}
\end{figure}

Comparison among model families isolates which ingredient of the regime-aware model, the partition or the restricted basis, is responsible for its extrapolation behavior. \Cref{fig:families} summarizes the replicated out-of-domain RMSE and the sampled violation rate \eqref{eq:oodviolation} for the four families, with the reference dataset marked by open circles. Although the restricted model has a median out-of-domain RMSE of 0.0279 against 0.3111 for the global polynomial, 0.2743 for the random forest, and 0.0946 for the unrestricted segmented model, it is the most accurate in every redraw. The restricted and unrestricted segmented models share the same inferred partition and have similar in-domain errors (\cref{tab:replication}), yet their out-of-domain errors differ by more than a factor of three. This contrast identifies the declared basis, rather than the partition alone, as the element that controls behavior beyond the data, because the fourth-degree terms of the unrestricted model are unconstrained in the margin. A similar ordering appears in the admissibility checks, where the median violation rates are 11.33\% for the global polynomial, 6.57\% for the random forest, and 3.86\% for the unrestricted segmented model. Notably, the restricted model records no violation in any of the 100 redraws, although the fit does not impose the inequalities and no interval or symbolic proof is performed. Consequently, the appropriate Passport status is \status{passed\_on\_grid} over the $15{,}600$ sampled points, which is a weaker statement than a continuous-domain certificate.

\begin{figure}[H]
\centering
\includegraphics[width=\textwidth]{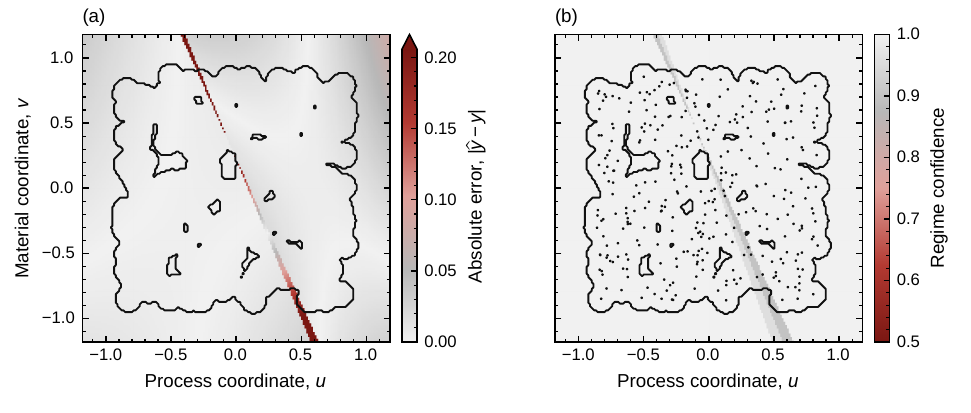}
\caption{Two-dimensional error and qualification maps on the reference dataset. (a) Absolute error of the restricted regime-aware model. (b) Regime confidence with the training locations. The solid contour in both panels bounds the qualified set; regions outside it remain numerically evaluable but are not qualified}
\label{fig:errorvalidity}
\end{figure}

Qualification finally converts the fitted surface into an explicit statement of where its predictions are supported by regime confidence, data support, and the sampled property checks. \Cref{fig:errorvalidity} maps the absolute error and the regime confidence \eqref{eq:regimeconfidence}, and it overlays the boundary of the qualified set on both panels so that errors and abstentions can be compared directly. Between the true and inferred transitions, the largest errors occupy a narrow strip, where the model applies the wrong local law and the error is of the order of the discontinuity. Within the same strip, regime confidence falls below the $0.80$ threshold, so the qualified set excludes it without reference to the true response. The set also excludes the extrapolation margin and several interior pockets in which the nearest training point lies farther than the distance threshold of 0.100. On the reference dataset, 55.8\% of the evaluation grid is qualified and the RMSE within the set is 0.0251, against 0.0365 over the whole grid, a reduction of 31.3\%. Replication confirms the effect, with a median qualified share of 55.0\% and median errors of 0.0159 and 0.0224, a reduction of 29.1\% that holds in 100.0\% of the redraws. This difference is not a model-to-model comparison, because the rule abstains on difficult points by design; it shows that the Passport can delimit a lower-risk subset and state explicitly which predictions remain unqualified.

\subsection{Sequential model discrimination and predictive calibration}
\label{subsec:resultsactive}

\begin{figure}[H]
\centering
\includegraphics[width=\textwidth]{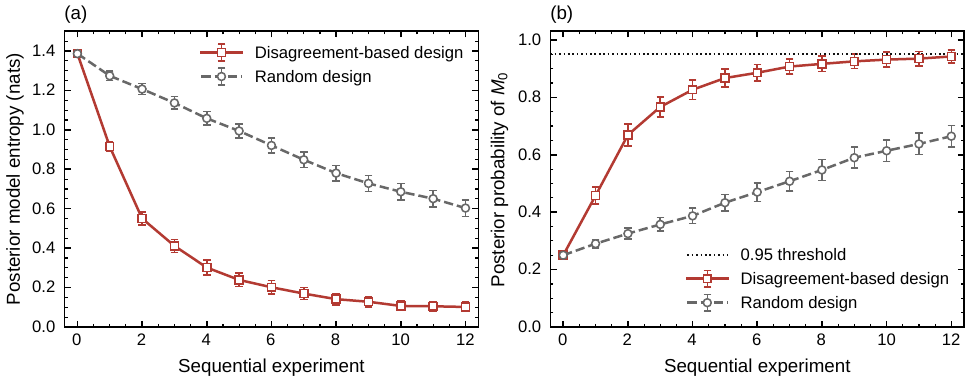}
\caption{Finite-committee model discrimination over 200 replicates. (a) Posterior model entropy. (b) Posterior probability of the data-generating equation $M_0$. Markers show means and bars show $\pm1.96$ standard errors; the dotted line marks the $0.95$ threshold}
\label{fig:active}
\end{figure}

Attention now turns from fitting to acquisition, where the relevant question is how quickly competing equations can be told apart under a fixed experimental budget. \Cref{fig:active} shows the mean posterior entropy and the mean posterior probability of the data-generating model over 200 replicates, for the disagreement-based and the random design. Both designs start from an entropy of $\ln4\approx1.39$, and after twelve experiments the disagreement-based design reaches 0.102 whereas random design reaches 0.603. Correspondingly, the final mean probability assigned to $M_0$ is 0.942 against 0.664, and most of the active gain is realized within the first four experiments. The mechanism is that the committee members differ only through cubic and quartic terms, so their predictions separate near $|x|=0.9$, where the disagreement outweighs the $32\%$ cost premium. Random design spends most of its budget in the interior of the interval, where the candidates are nearly indistinguishable at the stated noise level.

Collected in \cref{tab:activeresults}, the threshold statistics and the misspecification study qualify the interpretation of these mean curves in two respects. The disagreement-based design has a median first-passage time of 4 experiments and crosses the threshold by the horizon in 86.0\% of replicates, whereas random design crosses in 15.5\%, so its median is right-censored beyond experiment 12. Requiring three consecutive updates above the threshold lowers these proportions to 81.5\% and 9.5\%, and 4.0\% of the active replicates cross once and finish below the threshold. First passage is therefore best regarded as a descriptive metric of discrimination speed, and a deployment rule should rely on the sustained criterion or on a stricter stopping rule. When the data are generated by a law outside the committee, the active design still concentrates the posterior, placing at least $0.95$ on a single member in 93.0\% of replicates. Posterior concentration thus measures discrimination among the members of the committee, and it carries no information about whether the committee contains an adequate description of the data. Residual testing performed with \eqref{eq:adequacy} detects the misfit in 70.5\% of the active replicates but in only 15.5\% of the random ones, because observations placed near the interval ends expose the missing cubic term. Its false-alarm rates on the well-specified control are 3.0\% for the disagreement-based design and 5.0\% for the random design, both consistent with the nominal $5\%$ level. A residual 27.5\% of the misspecified active replicates remain both confident and unflagged, which motivates recording an adequacy status alongside every posterior probability in the Passport.

\begin{table}[H]
\centering
\caption{Sequential model-discrimination statistics over 200 replicates and twelve experiments. Crossing refers to the posterior probability of $M_0$ reaching $0.95$; the sustained criterion requires three consecutive updates above that level. In the misspecified study the data-generating law is outside the committee, and ``confident'' denotes a posterior probability of at least $0.95$ on any member}
\label{tab:activeresults}
\small
\begin{adjustbox}{max width=\textwidth}
\begin{tabular}{@{}lccccccc@{}}
\toprule
 & \multicolumn{4}{c}{Well-specified committee} & \multicolumn{2}{c}{Misspecified} & Control \\
\cmidrule(lr){2-5}\cmidrule(lr){6-7}\cmidrule(l){8-8}
 & Final mean & Crossing & Sustained & Median first & Confident & Flagged & Flagged \\
Design & $p(M_0)$ & (\%) & (\%) & passage & (\%) & (\%) & (\%) \\
\midrule
Disagreement-based & 0.942 & 86.0 & 81.5 & 4 & 93.0 & 70.5 & 3.0 \\
Random & 0.664 & 15.5 & 9.5 & $>12$ & 28.5 & 15.5 & 5.0 \\
\bottomrule
\end{tabular}
\end{adjustbox}
\end{table}

\begin{figure}[H]
\centering
\includegraphics[width=\textwidth]{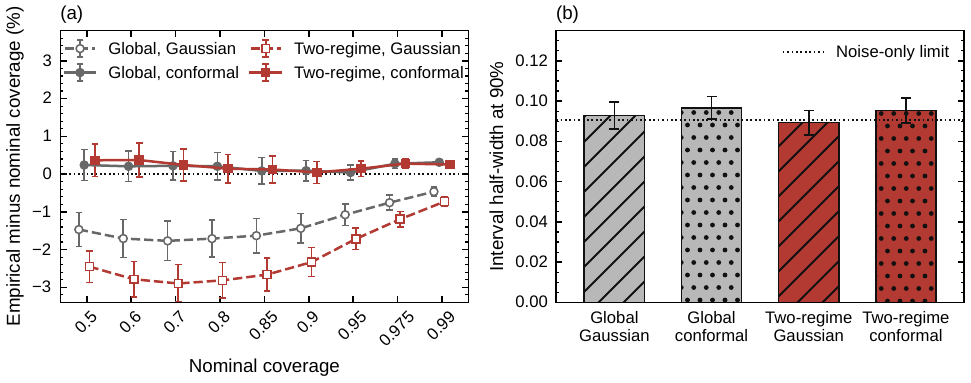}
\caption{Factorized calibration study over 200 redraws. (a) Mean difference between empirical and nominal coverage for two predictors and two interval rules, with $\pm1.96$ standard errors of the mean. (b) Mean interval half-width at the $90\%$ level, with standard deviations across redraws; the dotted line is the half-width of an oracle interval based on the noise alone}
\label{fig:calibration}
\end{figure}

Predictive calibration completes the assessment, since a qualified prediction is useful for design only when it also carries an interval that attains its stated coverage. On the reference dataset, the split-conformal interval for the two-regime model attains an empirical coverage of 0.902 at the nominal $90\%$ level, while the Gaussian interval for the global polynomial attains 0.887. Averaged over the nine nominal levels, however, the Gaussian baseline shows the smaller mean absolute calibration error on that dataset, 0.012 against 0.019. The factorized study in \cref{fig:calibration} shows that this ordering is specific to one realization and that it confounds the predictor with the interval rule. 

Over 200 redraws, the conformal rule has the lower mean calibration error for both predictors, 0.016 against 0.023 for the global polynomial and 0.018 against 0.026 for the two-regime model. At the $90\%$ level, the conformal coverages average 0.901 and 0.900, whereas the Gaussian coverages average 0.886 and 0.877, shortfalls of 1.4 and 2.3 percentage points. For the two-regime model, the larger shortfall for is consistent with selection optimism, because the breakpoint search lowers the fitting residuals on which the plug-in variance is based. Across redraws, the standard deviation of conformal coverage is 0.021, close to the binomial value of $0.019$ expected for 260 calibration points, which explains why a single dataset can depart from the nominal level by two percentage points. Valid coverage has a modest cost in sharpness, since the conformal half-width of 0.0952 exceeds the Gaussian half-width of 0.0893 by 6.7\% and the noise-only limit of 0.0905 by about $5\%$. Between predictors, the half-widths differ little because the noise standard deviation of $0.055$ dominates the model error in this benchmark, so the practical benefit of conformal calibration here is coverage validity rather than narrower intervals.

\subsection{External baselines and experimental pipe-friction data}
\label{subsec:resultsreal}

The external baselines are considered first on the synthetic benchmarks, where the data-generating law is known and extrapolation error can be measured against it. \Cref{tab:synthbaselines} reports the in-domain and out-of-domain RMSE of eight methods over 30 redraws of each benchmark, on the grids and domains of the preceding subsections. In one dimension, the regime-aware model has a median out-of-domain error of 0.0156, and the closest competitor is Operon with 0.0745, a factor of 4.8 higher, followed by the QLattice with 0.1161 and the Gaussian process with 0.1651. For the two dimensional benchmark, the corresponding errors are 0.0310, 0.0985, 0.1067, and 0.2217, and the regime-aware model is the more accurate in at least 97\% of the paired comparisons with each of the three symbolic regressors. In-domain differences are far smaller in one dimension, where Operon, the Gaussian process, and the QLattice reach 0.0078, 0.0085, and 0.0101 against 0.0060, so the methods separate chiefly outside the sampled domain. This comparison has a clear boundary, because both synthetic laws lie inside the hypothesis class of the regime-aware model and outside the natural reach of the external methods. Symbolic regression must instead approximate a switch with smooth operators, and the Gaussian process reverts to its prior mean away from the training data. The table therefore shows what is gained when a regime structure that is present is represented explicitly, and it does not rank the methods on laws of other forms.

\begin{table}[H]
\centering
\caption{External baselines on the synthetic benchmarks. Entries are the median and interquartile range of the RMSE against the noiseless law, in units of $10^{-2}$, over 30 redraws of each benchmark}
\label{tab:synthbaselines}
\footnotesize
\setlength{\tabcolsep}{4pt}
\begin{adjustbox}{max width=\textwidth}
\begin{tabular}{@{}lcccc@{}}
\toprule
 & \multicolumn{2}{c}{One-dimensional benchmark} & \multicolumn{2}{c}{Two-dimensional benchmark} \\
\cmidrule(lr){2-3}\cmidrule(l){4-5}
Method & In-domain & Out-of-domain & In-domain & Out-of-domain \\
\midrule
Regime-aware law (this work) & 0.60 [0.51, 0.74] & 1.56 [1.16, 2.50] & 1.64 [1.53, 2.34] & 3.10 [2.47, 3.97] \\
Symbolic regression (Operon) & 0.78 [0.67, 0.97] & 7.45 [4.04, 9.40] & 4.24 [4.06, 4.47] & 9.85 [8.43, 12.25] \\
Symbolic regression (Bingo) & 1.83 [1.55, 2.08] & 26.95 [14.93, 32.82] & 6.50 [6.19, 12.81] & 13.59 [12.47, 16.45] \\
Symbolic regression (QLattice) & 1.01 [0.91, 1.18] & 11.61 [8.13, 17.13] & 4.50 [4.27, 4.80] & 10.67 [9.62, 14.73] \\
Gaussian-process regression & 0.85 [0.80, 0.98] & 16.51 [11.69, 18.18] & 3.50 [3.37, 3.67] & 22.17 [20.08, 28.42] \\
Random forest & 1.89 [1.70, 2.19] & 41.18 [39.38, 42.93] & 6.58 [6.27, 6.95] & 27.75 [26.96, 28.30] \\
Sparse library regression & 1.17 [1.10, 1.22] & 31.00 [25.21, 34.97] & 4.63 [4.58, 4.70] & 31.07 [26.30, 36.44] \\
Global polynomial (degree 5) & 1.51 [1.48, 1.55] & 19.58 [17.92, 21.58] & 4.63 [4.59, 4.69] & 31.68 [28.31, 36.15] \\
\bottomrule
\end{tabular}
\end{adjustbox}
\end{table}

\begin{figure}[H]
\centering
\includegraphics[width=\textwidth]{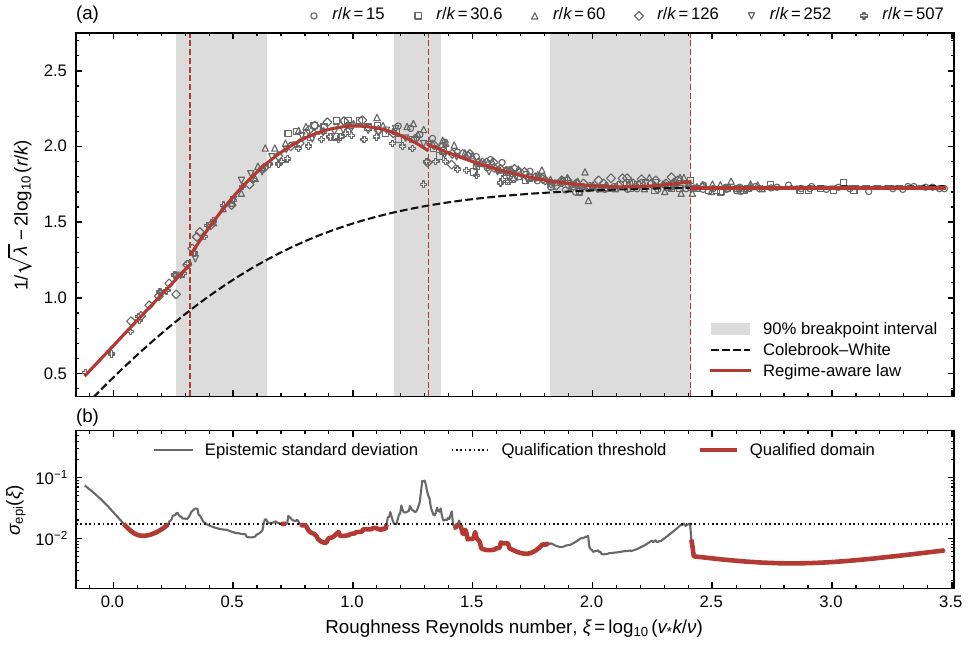}
\caption{Regime-aware law for Nikuradse's rough-pipe measurements in the similarity coordinates \eqref{eq:collapse}. (a) Observations for the six relative roughnesses, the selected law with its breakpoints, the 90\% bootstrap intervals of the breakpoints, and the Colebrook--White correlation \eqref{eq:colebrook}. (b) Bootstrap epistemic standard deviation, the qualification threshold, and the qualified domain in red}
\label{fig:nklaw}
\end{figure}

Attention now turns to the experimental data, beginning with the regimes and local laws that the demonstrator identifies in the similarity coordinates. \Cref{fig:nklaw} shows the 362 observations, the selected law, and the Colebrook--White correlation in its upper panel, and the bootstrap epistemic standard deviation with the qualified domain in its lower panel. Under the selection rule, four regimes are retained, since the criterion falls by 989, 101, and 65 units when the second, third, and fourth regimes are added, but by only 0.1 units for a fifth. With 12 coefficients and breakpoints, the resulting law reproduces the data with an RMSE of 0.038 in $\eta$, against 0.347 for the Colebrook--White correlation. The correlation is monotonic by construction and lies up to 0.68 below the fitted law near $\xi=1$, where the measurements rise to a maximum of $\eta\approx2.14$ before descending to the rough-wall plateau. This inflection is the established signature of uniform sand-grain roughness \citep{nikuradse1950laws,colebrook1939turbulent}, and the regime-aware model represents it by a rising and a falling transitional regime. Covering 56.7\% of the sampled range of $\xi$, the qualified domain excludes the three breakpoint intervals together with the sparsely sampled lower end.

Local laws and their relation to the classical description are collected in \cref{tab:nklaw}, which lists each regime with its range, its selected expression, and its number of observations. The outer regimes correspond to the hydraulically smooth and fully rough limits \eqref{eq:classicallaws}, for which a linear and a constant law are selected in 90.6\% and 88.8\% of the bootstrap refits. The fitted plateau is 1.726, with a 90\% interval of $[1.722,1.736]$, which lies $0.014$ below the classical constant of $1.74$ and changes the friction factor by $0.5$ to $0.7\%$. This difference reflects where the plateau is taken to begin, because the model places its onset at $\xi=2.41$, whereas the 149 observations above the classical fully rough limit of $v_{*}k/\nu\approx70$ \citep{schlichting2017boundary}, taken here as $\xi=1.83$, have a mean of 1.738. With a bootstrap interval of $[1.82,2.41]$, that breakpoint's interval extends down to the classical limit, so the data do not locate the onset of the fully rough regime more sharply than this range. In the smooth regime the mean slope over $0\leq\xi\leq0.3$ is 1.68, with an interval of $[1.58,1.98]$ that approaches but does not contain the asymptotic value of two. Only 18 observations fall in that regime, all at Reynolds numbers below $4\times10^{4}$, so the estimate describes the lower end of the measured range and not the asymptotic smooth-pipe law. Comparatively, the regime count is less certain than the outer laws, since 37.2\% of the refits return four regimes and 46.6\% return five, in line with the near tie between the two in the criterion.

\begin{table}[H]
\centering
\caption{Regime-aware law selected for Nikuradse's measurements, with $\xi$ and $\eta$ defined in \eqref{eq:collapse}. The 90\% bootstrap intervals of the three breakpoints are $[0.26,0.64]$, $[1.17,1.37]$, and $[1.82,2.41]$}
\label{tab:nklaw}
\small
\begin{adjustbox}{max width=\textwidth}
\begin{tabular}{@{}cllcl@{}}
\toprule
Regime & Range & Selected local law & Observations & Physical interpretation \\
\midrule
1 & $\xi<0.32$ & $\eta=0.684+1.676\,\xi$ & 18 & Hydraulically smooth \\
2 & $0.32\leq\xi<1.31$ & $\eta=0.305+3.618\,\xi-1.787\,\xi^{2}$ & 109 & Transitional, rising \\
3 & $1.31\leq\xi<2.41$ & $\eta=3.659-1.811\,\xi+0.426\,\xi^{2}$ & 175 & Transitional, falling \\
4 & $\xi\geq2.41$ & $\eta=1.726$ & 60 & Fully rough \\
\bottomrule
\end{tabular}
\end{adjustbox}
\end{table}

Predictive accuracy under the four protocols is reported in \cref{tab:nkbench} for every method and both coordinate systems, as the mean absolute percentage error of the friction factor. In the similarity coordinates, five methods are practically indistinguishable in distribution, with cross-validated errors of 1.03\% for the Gaussian process, 1.08\% for the regime-aware law and the QLattice, 1.14\% for Operon, and 1.23\% for the random forest. When an entire pipe is held out, the ordering changes little with the QLattice attaining 1.13\%, the regime-aware law 1.18\%, the Gaussian process 1.19\%, and Operon 1.26\%, with a range of 1.22 to 1.28\% across its seeds. These values are close to the scatter of the measurements, so the experimental data do not support a claim that the regime-aware law is more accurate than the strongest baselines within the fitted range. 

Its distinguishing property is the form of the result, namely 12 coefficients and breakpoints in four low-order laws, against a median of 40 nodes of nested quotients and hyperbolic tangents for Operon and no closed form for the nonparametric methods. Differences in accuracy emerge beyond the fitted range of $\xi$, where the regime-aware law extrapolates its constant regime with an error of 0.49\%, which equals that of the QLattice. Following these are the random forest, the Gaussian process, and Operon with 0.59\%, 1.02\%, and 2.40\% respectively, so that only two of the three symbolic regressors extrapolate the plateau reliably. In that protocol, the polynomial methods and Bingo fail, with errors between 8.16\% and 43.73\%, whereas the Colebrook--White correlation is accurate there (0.68\%) but not in the transition, which raises its error over all observations to 9.11\%.

\begin{table}[H]
\centering
\caption{Mean absolute percentage error \eqref{eq:mape} of the predicted friction factor on Nikuradse's data. The protocols are fivefold cross-validation (CV), leave-one-pipe-out (Pipe), Reynolds numbers above $10^{5.5}$ ($\Rey$), and $\xi>2.8$ (Rough). Operon entries are medians over five seeds. The Colebrook--White correlation has no fitted parameters, so its first two entries are its error over all observations}
\label{tab:nkbench}
\footnotesize
\setlength{\tabcolsep}{4.5pt}
\begin{adjustbox}{max width=\textwidth}
\begin{tabular}{@{}lcccccccc@{}}
\toprule
 & \multicolumn{4}{c}{Similarity coordinates} & \multicolumn{4}{c}{Raw coordinates} \\
\cmidrule(lr){2-5}\cmidrule(l){6-9}
Method & CV & Pipe & $\Rey$ & Rough & CV & Pipe & $\Rey$ & Rough \\
\midrule
Regime-aware law (this work) & 1.08 & 1.18 & 1.15 & 0.49 & 1.98 & 4.26 & 2.57 & 8.79 \\
Symbolic regression (Operon) & 1.14 & 1.26 & 1.18 & 2.40 & 2.84 & 4.84 & 6.01 & 12.41 \\
Symbolic regression (Bingo) & 1.69 & 2.98 & 3.12 & 43.73 & 5.14 & 8.63 & 8.91 & 5.82 \\
Symbolic regression (QLattice) & 1.08 & 1.13 & 1.13 & 0.49 & 2.09 & 6.73 & 6.59 & 18.50 \\
Gaussian-process regression & 1.03 & 1.19 & 1.45 & 1.02 & 0.76 & 7.57 & 4.03 & 3.76 \\
Random forest & 1.23 & 1.33 & 1.10 & 0.59 & 3.14 & 22.62 & 5.00 & 19.48 \\
Sparse library regression & 1.24 & 1.64 & 2.81 & 8.16 & 1.58 & $>100$ & 11.17 & 76.57 \\
Global polynomial (degree 5) & 1.99 & 3.46 & 6.54 & 43.73 & 1.57 & 7.71 & 11.17 & 72.75 \\
Colebrook--White correlation & 9.11 & 9.11 & 2.05 & 0.68 & -- & -- & -- & -- \\
\bottomrule
\end{tabular}
\end{adjustbox}
\end{table}

Leveraging the raw coordinates leads to a different picture, which underlines the role that the typed, dimensionless representation plays when a model is transferred to an unseen pipe. Interpolation is unaffected or even improved, the Gaussian process reaching 0.76\%, but every method loses accuracy when a pipe is held out, because the roughness coordinate then takes a value that is absent from training. In that protocol, the two-regime linear-boundary demonstrator has the lowest error, 4.26\%, yet this is 3.6 times its error in the similarity coordinates. It is also not the best raw-coordinate method under cross-validation or in the fully rough protocol, where the Gaussian process is the more accurate in both cases. A single linear boundary is too restrictive for a response with three physical regimes and curved transitions, which is a limitation of the demonstrator and not of the formulation \eqref{eq:mixture}. In fact, the comparison indicates that for these data, the choice of dimensionless coordinates contributes more to transfer accuracy than the choice of regressor does. Even the best raw-coordinate error for an unseen pipe is about three times the error of the random forest in the similarity coordinates, which is the least accurate of the five leading methods there.

\begin{figure}[H]
\centering
\includegraphics[width=\textwidth]{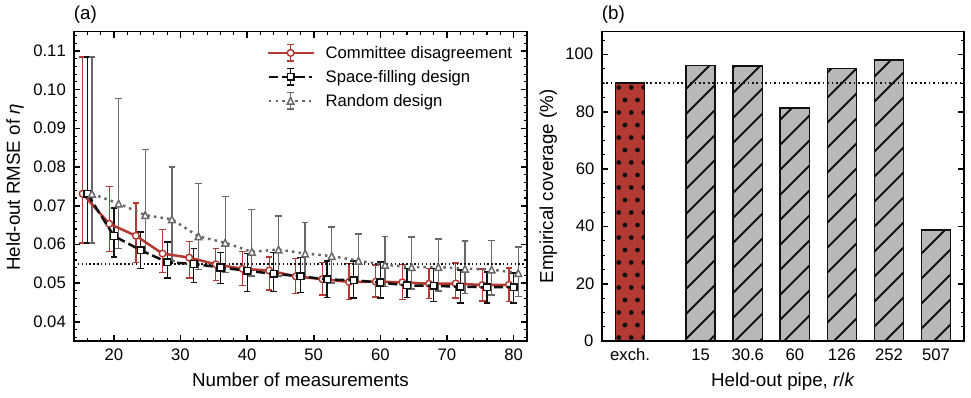}
\caption{Acquisition and calibration on the experimental data. (a) Held-out RMSE of $\eta$ against the number of measurements for three selection rules; markers show medians and bars show interquartile ranges over 200 runs, and the dotted line marks the target. (b) Empirical coverage of 90\% split-conformal intervals under exchangeable splits (first bar) and for each held-out pipe; the dotted line marks the nominal level}
\label{fig:nkactive}
\end{figure}

Utilizing the same data, the remaining components of the loop are assessed with results that are favorable in one respect, neutral in a second, and restrictive in a third. Under leave-one-pipe-out validation, the qualification rule accepts 43.9\% of the held-out observations, for which the mean error is 1.08\% against 1.26\% for the remainder. Among qualified predictions, the share with an error above $3\%$ falls from 7.9\% to 2.5\%, so the rule removes large errors more effectively than it lowers the mean, as expected of an abstention rule built on breakpoint and bootstrap uncertainty. \Cref{fig:nkactive} presents the acquisition results in its left panel and the calibration results in its right panel, both obtained with the regime-aware law in the similarity coordinates. 

In the pool-based study, disagreement-based and space-filling selection reach the target RMSE of 0.055 after a median of 32 and 28 measurements. Random selection requires a median of 52 measurements and reaches the target within 80 measurements in only 71\% of runs, against 94\% and 94\% for the other two rules. Disagreement-based selection is more accurate than random selection in 68\% of runs at 40 measurements, but in only 46\% of the comparisons with the space-filling design, from which it cannot be distinguished. For a single input coordinate and a goal of uniform accuracy, a model-based rule thus offers no advantage over a geometric design, and its value lies in separating competing structural hypotheses, as in the committee study of \cref{subsec:resultsactive}. Split-conformal intervals with a mean half-width of 0.073 in $\eta$ attain a coverage of 90.1\% under exchangeable splits, in agreement with the nominal level. Coverage for a held-out pipe averages 85.5\% and ranges from 98.0\% for $r/k=252$ to 38.8\% for $r/k=507$, the smoothest pipe, whose observations lie systematically below the common curve in the transitional regimes. The similarity collapse is thus accurate to about one percent in the mean but not exchangeable across pipes, and an interval calibrated on some specimens does not carry its guarantee to another.

\subsection{Further experimental datasets}
\label{subsec:resultsmulti}

\begin{figure}[H]
\centering
\includegraphics[width=\textwidth]{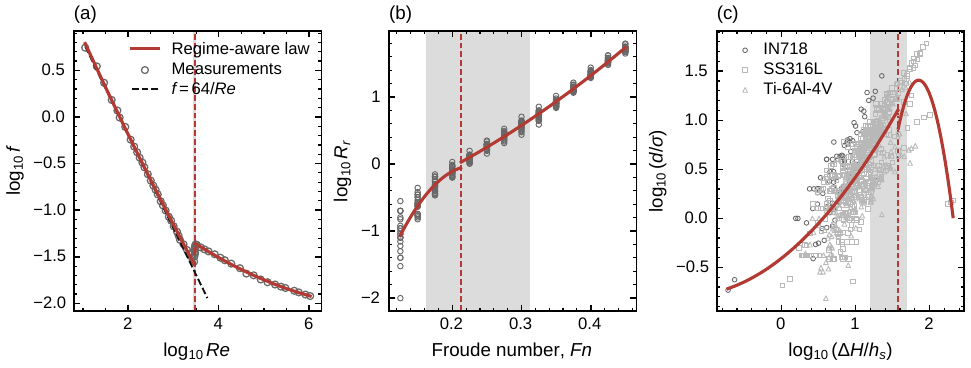}
\caption{Regime-aware laws for three further experimental datasets, with the 90\% bootstrap intervals of the breakpoints shaded. (a) Smooth-pipe friction factor from the Oregon facility, with the laminar law. (b) Residuary resistance of the Delft yacht hulls against the Froude number. (c) Normalized melt-pool depth against normalized enthalpy \eqref{eq:enthalpy} for three alloys in laser powder-bed fusion}
\label{fig:multidata}
\end{figure}

The three further datasets place the pipe-roughness result in context, and \cref{fig:multidata} shows the regime-aware law selected for each of them. For smooth-pipe friction the selection rule returns three regimes, with criterion gains of 144 and 32 units for the second and third and of 7.0 units for a fourth. The first breakpoint places the end of laminar flow at $\Rey=2885$, with a 90\% bootstrap interval of $[2723,3128]$, and the second places the start of the turbulent branch at $\Rey=3063$, so that the intermediate regime contains the six transitional observations. In the laminar regime the fitted law gives $f\Rey=64.7$ at $\Rey=100$, with an interval of $[64.5,67.1]$, and a logarithmic slope of $-1.000$ between $\Rey=30$ and $300$, against the exact values of $64$ and $-1$. The selected laminar law is nevertheless quadratic, because the measurements rise above $64/\Rey$ by 14\% on average between $\Rey=10^{3}$ and the transition. A hard regime switch is thus located from 59 observations, to within about eight percent in Reynolds number, without prior information on the number or position of the regimes. The regime count is fragile at this sample size, however, since only 17.8\% of the refits return three regimes and 82.0\% return more, which we attribute to the duplicated observations that case resampling introduces into short segments. For the yacht series and the melt-pool compilation the rule returns two regimes each, with breakpoints at $\Fn=0.21$ and at $\Delta H/h_s=37$, which corresponds to $\xi=1.57$ in the coordinate of \eqref{eq:enthalpy}. Their bootstrap intervals, $[0.16,0.31]$ in $\Fn$ and $[1.20,1.69]$ in $\xi$, are wide in relation to the sampled ranges, so that neither breakpoint is sharply determined.

\Cref{tab:multibench} reports the predictive errors of all methods on the three datasets, with the typed coordinate alone and, where available, with all recorded inputs. For smooth-pipe friction, the Gaussian process and the regime-aware law have the lowest cross-validated errors, 5.55\% and 5.59\%, followed by the QLattice with 6.90\% and Operon with 9.28\%. Under extrapolation beyond $\Rey=10^{5}$ the regime-aware law is the most accurate method, at 13.8\%, ahead of the QLattice at 15.8\% and Operon at 18.2\%, whereas the error of the Gaussian process, which has no turbulent law to extrapolate, exceeds $100\%$. For the yacht series, the Froude number alone leaves an error of 16.4 to 16.9\% for every method, which reflects a dependence on hull form that a single coordinate cannot represent. The regime-aware law offers no advantage there, and under extrapolation to high Froude numbers its error of 17.2\% is larger than the 9.25\% of the Gaussian process and the 11.3\% of Operon. With all six inputs the random forest lowers the hull-transfer error to 14.5\%, while the Gaussian process deteriorates to 39.7\%, so the additional inputs help only some of the baselines. For melt-pool depth, the median errors in the typed coordinates lie between 45.4\% and 50.8\% for every method and both holdouts, and with all eight inputs they fall only to 38.9\% for an unseen alloy with Operon and to 34.2\% for unseen sources with the QLattice.

\begin{table}[H]
\centering
\caption{Percentage errors on three further experimental datasets: mean absolute percentage errors of the friction factor and of the residuary resistance, and median absolute percentage errors of the melt-pool depth. CV denotes fivefold cross-validation, Extrap.\ the high-Reynolds or high-Froude protocol, and Hull, Alloy, and Source the grouped holdouts. Operon entries are medians over five seeds, and dashes mark combinations that are not defined}
\label{tab:multibench}
\footnotesize
\setlength{\tabcolsep}{3.6pt}
\begin{adjustbox}{max width=\textwidth}
\begin{tabular}{@{}lccccccccc@{}}
\toprule
 & \multicolumn{2}{c}{Smooth pipe} & \multicolumn{2}{c}{Yacht, $\Fn$ only} & Yacht, all & \multicolumn{2}{c}{Melt pool, typed} & \multicolumn{2}{c}{Melt pool, all} \\
\cmidrule(lr){2-3}\cmidrule(lr){4-5}\cmidrule(lr){6-6}\cmidrule(lr){7-8}\cmidrule(l){9-10}
Method & CV & Extrap. & Hull & Extrap. & Hull & Alloy & Source & Alloy & Source \\
\midrule
Regime-aware law (this work) & 5.59 & 13.8 & 16.9 & 17.2 & -- & 46.8 & 47.4 & -- & -- \\
Symbolic regression (Operon) & 9.28 & 18.2 & 16.8 & 11.3 & 18.2 & 47.4 & 47.9 & 38.9 & 35.3 \\
Symbolic regression (Bingo) & 14.0 & 50.8 & 16.7 & $>100$ & 17.5 & 47.6 & 47.5 & 44.7 & 36.0 \\
Symbolic regression (QLattice) & 6.90 & 15.8 & 16.5 & 21.2 & 18.4 & 45.4 & 47.8 & 80.6 & 34.2 \\
Gaussian-process regression & 5.55 & $>100$ & 16.9 & 9.25 & 39.7 & 45.4 & 48.0 & 56.7 & 47.0 \\
Random forest & 14.2 & 63.1 & 16.5 & 58.7 & 14.5 & 47.8 & 50.8 & 43.2 & 39.8 \\
Sparse library regression & 10.1 & $>100$ & 16.4 & $>100$ & -- & 46.7 & 48.2 & -- & -- \\
Global polynomial (degree 5) & 10.7 & 85.1 & 16.7 & $>100$ & -- & 47.0 & 48.0 & -- & -- \\
\bottomrule
\end{tabular}
\end{adjustbox}
\end{table}

Of particular interest is the melt-pool result, precisely because no method performs well on it, and the residuals of the regime-aware law indicate the reason. Their standard deviation is 0.27 in $\log_{10}(d/\sigma)$ between the means of the 33 sources, against 0.19 within sources, so systematic offsets between laboratories, of a factor of 1.8 in depth, exceed the scatter within any one of them. Moreover, the detected breakpoint does not coincide with the melt-pool modes reported by the sources, since 65\% of the 379 labeled tracks below it and 40\% of those above it are classified as keyhole. Supported by only 48 tracks, the upper regime is therefore regarded as an artifact of heterogeneous sources and not as the transition from conduction to keyhole melting. 

Taken together, the four experimental datasets show a consistent pattern, which depends on how sharply the regimes are defined in the chosen coordinate. Where regimes are sharp and physically established, as in smooth pipes, the regime-aware law is the most accurate method under extrapolation and equal to the best under interpolation. Where the transition is gradual, as in rough pipes, it equals the strongest baselines in accuracy and differs from them only in the form of the law that it returns. Where the chosen coordinate carries no identifiable regime structure, as for the yacht and melt-pool data, it reduces to a low-order law of average accuracy without an extrapolation advantage. In every interpolation and transfer column of the typed coordinates its error lies within $1.4$ percentage points of the best method, so the explicit regime structure costs little when it is not needed.

\subsection{Implications and scope of the evidence}
\label{subsec:implications}

Collectively, the results support the principal conceptual change proposed here, namely that an equation is no longer the terminal object of discovery. Instead, the terminal object is a versioned evidence package, within which a slightly more accurate expression may be set aside when its regime boundary is unstable, its interval is poorly calibrated, or it fails a required property check. Illustrating the point, the unrestricted segmented models the point because it matches the restricted model in-domain yet triples the out-of-domain error and violates the declared properties in a median of 3.86\% of sampled points. The Passport also provides an interface between scientific machine learning and engineering governance, because it gathers in one record the items that different specialists must audit. A simulation engineer can inspect the qualified domain and solver tests, an experimentalist the proposed discriminating measurement, a domain scientist the assumptions and physical restrictions, and a data steward the provenance. A structured record makes disagreements, missing evidence, and unsupported extrapolation explicit and machine-actionable, where they would otherwise be scattered across separate files and informal notes. The experimental study gives the argument a concrete form, since five methods predict the friction factor of an unseen pipe to within 0.20 percentage points of one another. What separates the regime-aware result from the others is the record attached to it, which states the regimes, the breakpoint intervals, the qualified domain, and the conditions under which its intervals lose coverage.

Results from the sequential-design study further clarify why scientific model discrimination differs from generic uncertainty sampling, which selects observations wherever the predictive variance is largest. Two equations may both be uncertain in a region while making nearly identical predictions there, so that an additional observation yields little structural information; this is the situation of the committee near the origin. Accordingly, the full objective \eqref{eq:active} targets model identity, regime identity, and validity-boundary information rather than variance alone, and the demonstrator approximates only its first term through disagreement. The misspecification study adds that discrimination is always conditional on the hypotheses considered, which parallels the role of formal verification in the framework. A formal method can verify a stated property of a stated mathematical object, but it cannot establish that the object is the correct empirical law. Consequently, the strongest defensible statement is conditional: given the parsed equation, numerical semantics, bounded domain, and assumptions, a specified checker establishes, fails to establish, or refutes the property.

Results from the control studies also delimit when a regime-aware representation should be preferred to a single global equation, which remains the better choice whenever one law is physically justified and identifiable. Splitting a law that is physically uniform would increase variance, obscure continuity, and create artificial transitions, and the null control shows that the selection rule declines to do so in at least 99\% of such datasets. Therefore, the framework is not piecewise by default; it represents uncertainty about whether multiple regimes are required and merges regimes when the evidence for a boundary is weak. In practice, adoption can proceed through deployment levels of increasing evidential strength, which allows partial use without presenting sampled diagnostics as formal certification. A descriptive level records the declared equation, data summary, and provenance, and a typed level adds unit, tensor, variable-role, and assumption checks. An empirically qualified level adds the support domain, calibrated intervals, and explicit abstention, and a property-verified level adds symbolic, interval, or solver-specific evidence over a declared domain. Finally, a closed-loop level adds prospective, safety-constrained model discrimination with versioned updates, and the present demonstrator operates at the empirically qualified level with a prototype of the closed loop.

Interpretation of the evidence presented here is subject to several scope boundaries, each of which reflects a deliberate design choice and also defines a concrete direction for further work. Evidence comprises two synthetic laws and four experimental datasets, each analyzed in at most two typed coordinates, which is a standard choice for establishing mechanisms. It does not yet address high-dimensional, history-dependent, or partially observed systems, for which neither the regime search nor the qualification rule has been exercised. On the experimental data the regime-aware law exceeds the strongest baselines only under extrapolation of the smooth-pipe law, equals them for rough pipes, and is surpassed for the yacht and melt-pool data once the baselines receive all recorded inputs. Moreover, its synthetic advantage is obtained on laws inside its own hypothesis class, so these results should not be generalized to arbitrary functional forms. 

The comparison covers three symbolic-regression systems but not every family, since PySR \citep{cranmer2023interpretable} and neural-guided regressors \citep{petersen2019deep,biggio2021neural} were not run. For experimental studies, the typed coordinates were taken from established theory and not discovered, and the raw-coordinate results show that the present boundary search does not replace that step. The demonstrator implements breakpoint and linear-boundary search with low-order polynomial libraries, so the experiments support the components listed in Appendix~\ref{app:mapping}. Unrestricted symbolic search, continuous-domain verification, and learned safety constraints are accordingly reserved for subsequent implementation and are not claimed here. Finite-grid checks cannot exclude violations between sampled points, although the low-degree polynomials used here are amenable to interval or symbolic analysis that would upgrade the recorded status. Additionally, the local laws are fitted independently, so the experimental law is discontinuous by up to 0.059 in $\eta$ at its breakpoints, which the Passport records as a failed continuity check and which a constrained fit would remove. 

Different equations can be observationally equivalent on a finite domain, and hidden variables, correlated controls, or insufficient excitation can prevent structural identification altogether. In such cases the framework should report equivalence classes or abstain, rather than force a unique law that the data cannot distinguish from its rivals. Although the adequacy test introduced above mitigates committee misspecification, it leaves close to $30\%$ of misspecified cases unflagged at the present sample size, so richer committees and sequential adequacy monitoring are natural extensions. Conformal coverage is established here under exchangeability, and the held-out-pipe result shows that it can fall far below the nominal level for a new specimen. Machine, material, or regime shift therefore calls for group-aware or shift-aware calibration together with monitoring of covariate and residual drift \citep{tibshirani2019conformal,barber2023conformal}. Interval bounds can become loose in high dimensions and exact satisfiability can be costly, which makes decomposition, adaptive subdivision, and monotonicity certificates necessary for scaling verification. Finally, a machine-readable Passport depends on organizational rules that determine who may change thresholds, override abstention, or promote a record to a higher deployment level.

\section{Prospective validation in metal additive manufacturing}
\label{sec:am}

A prospective physical study in the intended application domain would best address the scope boundaries identified above, and this section specifies such a study without reporting completed additive-manufacturing experiments. The retrospective melt-pool analysis of \cref{subsec:resultsmulti} indicates what such a study must control, since offsets between literature sources amounted to a factor of 1.8 in depth and no regressor predicted the depth for unseen sources with a median error below 34.2\%. Metal powder-bed fusion is a demanding testbed because melt-pool behavior, defect formation, microstructure, residual stress, anisotropy, and fatigue emerge across interacting thermal, fluid, mechanical, and metallurgical regimes \citep{king2015laser,debroy2018additive,francois2017modeling,korner2016additive,khairallah2016laser,grasso2017process}. Physics-based simulations are informative but costly and sensitive to uncertain boundary conditions and material properties, which makes interpretable, regime-dependent relations valuable as fast surrogates. Of the two proposed linked tasks, the first identifies equations for melt-pool width, depth, and cooling rate as functions of laser power, scan speed, beam diameter, layer conditions, and material properties. Conduction, keyhole, and unstable melting regimes would be represented explicitly in this task, since each is governed by a different balance of heat-transfer mechanisms. Complementing this task, the second identifies a regime-aware fatigue or crack-growth law conditioned on porosity, surface state, build orientation, residual stress, and loading ratio. By supplying process-regime and thermal history variables from the first task to the second, the proposed study creates a connected scientific chain rather than two unrelated applications.

Data quality and provenance determine whether the resulting Passports can be audited, so the study should combine established benchmark measurements, local experimental builds, calibrated simulations, and targeted confirmatory experiments. Each observation should carry the machine, alloy batch, powder history, geometry, layer thickness, atmosphere, and scan strategy under which it was produced. It should also record the sensor calibration, reconstruction pipeline, boundary conditions, and measurement uncertainty, together with hashes of the raw and processed data \citep{wilkinson2016fair}. Simulations should preserve mesh, time step, constitutive law, solver version, and numerical tolerance, and missing metadata should be represented as an explicit uncertainty source rather than imputed silently. Random point splits are insufficient for this purpose, because they do not test transfer across the conditions that matter in deployment, such as a change of machine or alloy batch. The validation plan should therefore predeclare a held-out machine and material batch, a held-out process regime and transition band, a held-out scan strategy or geometry family, and a held-out build orientation and loading ratio. It should also reserve a temporal holdout of builds collected after the model structures, thresholds, and performance endpoints have been frozen. The leave-one-pipe-out protocol of \cref{subsec:resultsreal} is the single-factor precedent for these holdouts, and its coverage result indicates that calibration groups must be defined at the level of the machine or batch.

The comparative design should be equally explicit so that any advantage can be attributed to the framework rather than to unequal information or tuning. \Credo should be compared with sparse identification where derivatives are meaningful \citep{brunton2016discovering,rudy2017data}, with AI Feynman or PySR \citep{udrescu2020ai,cranmer2023interpretable}, and with a modern transformer or deep symbolic regressor \citep{kamienny2022end,landajuela2022unified}. The comparison should further include a physics-informed black-box model \citep{karniadakis2021physics}, ensemble uncertainty \citep{lakshminarayanan2017simple}, and conventional design of experiments, with all methods receiving the same raw information, holdouts, and computational budget. Performance should be reported over repeated seeds, builds, and material or machine blocks, with uncertainty intervals and with sensitivity to sample size, noise, regime separation, and incorrect physical priors. After retrospective fitting, the leading equations and their Passports should be frozen and archived before any confirmatory measurement is taken, so that the prospective test cannot be adapted to its outcome. New experiments should then be selected in three strata, namely a space-filling control design, a conventional factorial or response-surface design, and a \Credo design that maximizes safety-constrained expected model discrimination. The primary endpoint should be the experimental cost required to eliminate incorrect structures or to reach a predeclared sustained posterior and calibration criterion, analyzed with methods for censored outcomes \citep{kaplan1958nonparametric}. Secondary endpoints should include transition-boundary error, held-out-machine RMSE, interval coverage, verified-property status, solver convergence, and fatigue-prediction utility. Laboratory personnel should remain blinded to the favored equation until measurement quality control is complete, which protects the confirmatory data from inadvertent selection effects.

An equation intended for simulation should finally be assessed inside the target solver, because pointwise accuracy does not guarantee numerical usability. For constitutive or closure relations, the Passport should report Newton convergence, tangent consistency, step-size sensitivity, mesh sensitivity, and behavior under cyclic or nonproportional paths. A pointwise-accurate relation may still be unusable if it produces a poorly conditioned tangent or an unstable integration, and such outcomes belong in the failure record. Solver failures therefore become explicit Passport counterexamples rather than being omitted from the evaluation, which closes the loop between discovery, qualification, and the engineering use for which the equation is intended.

\section{Conclusions}
\label{sec:conclusion}

This paper introduced \Credo, a framework that treats engineering equation discovery as a closed loop of law identification, regime inference, qualification, uncertainty calibration, property verification, and active model discrimination. Central to the proposed methodology is the distinction between discovering an expression that accurately represents observed data and establishing an engineering equation whose applicability is supported by explicit evidence. Its central output, the Equation Passport, binds a candidate law to its assumptions, evidence, validity limits, failures, provenance, and proposed next experiment. By consolidating these elements into a persistent, versioned record, the framework makes explicit the conditions under which an equation may be utilized, challenged, or revised. The paper also established an evidence vocabulary that separates grid-level checks from symbolic or interval verification, so that the strength of every recorded statement matches the method that produced it. Collectively, these contributions extend the objective of equation discovery beyond predictive accuracy to encompass physical admissibility, qualified applicability, and transparent communication of the limitations of supporting evidence. 

A reproducible demonstrator instantiated a restricted subset of the architecture and was evaluated over independent redraws of two synthetic laws, on four experimental datasets, and against seven baselines. Fixed-basis regime-aware models reduced the median out-of-domain error by 92.1\% in one dimension and by 91.0\% in two dimensions relative to global polynomials, and they were the more accurate model in every redraw. A null control showed that the selection rule introduces a spurious regime in at most 1.0\% of datasets, and a smooth-transition sweep located the width beyond which a hard switch loses accuracy. The restricted two-dimensional model produced no sampled property violation in 100 redraws, and the qualification rule isolated a subset of the evaluation domain with 29.1\% lower error. Split-conformal intervals attained nominal coverage, whereas plug-in Gaussian intervals fell short by up to 2.3 percentage points at the $90\%$ level. Committee disagreement discriminated among candidate equations in a median of 4 experiments, and a residual adequacy test flagged 70.5\% of the cases in which no candidate was correct. On Nikuradse's 362 measurements, the demonstrator identified four regimes, recovered the fully rough plateau to within $0.014$ of the classical constant, and predicted the friction factor of an unseen pipe with an error of 1.18\%. That accuracy matches the QLattice, Gaussian-process regression, and Operon, while the result remains a closed-form law with 12 coefficients and breakpoints that extrapolates beyond the fitted range with an error of 0.49\%. 

The same study exposed two limits, since conformal coverage fell to 85.5\% on average for unseen pipes and disagreement-based acquisition did not improve on a space-filling design. Three further datasets delimited the result, the first of which was favorable: on smooth-pipe friction the demonstrator located the laminar--turbulent transition at $\Rey=2885$ and had the lowest extrapolation error. On yacht-resistance and melt-pool data, which lack a sharp regime in the chosen coordinate, it matched the baselines without improving on them. These outcomes are proof-of-mechanism results, and they do not constitute unrestricted symbolic-law discovery, continuous-domain certification, learned safety filtering, or validation in the intended application domain.

The decisive next step is a prospective, solver-in-the-loop engineering study in which the similarity variables are themselves discovered, the symbolic search is unrestricted, and machine, material, and regime holdouts are predeclared. Such a study should also harmonize measurement definitions across sources, include further families of symbolic regressors as comparators, and contain at least one prospectively selected discriminating experiment. Success should be judged not only by equation recovery or mean error, but also by whether engineers receive an interpretable law together with a calibrated and bounded statement of where it applies. It should equally be judged by whether every claimed property is backed by evidence of the appropriate level, whether unsupported conditions are flagged explicitly, and whether the record proposes an experiment capable of challenging the current model.


\backmatter

\bmhead{Supplementary information}
The reproducibility package that accompanies this article contains the analysis and figure-generation code, the bundled datasets with their checksums, all generated results, and a machine-readable Equation Passport for the rough-pipe law.

\section*{Declarations}

\bmhead{Funding}
This research received no specific grant from funding agencies in the public, commercial, or not-for-profit sectors.

\bmhead{Competing interests}
The authors have no competing interests to declare that are relevant to the content of this article.

\bmhead{Data availability}
Nikuradse's measurements \citep{nikuradse1950laws}, as distributed in the Penn Machine Learning Benchmarks archive \citep{olson2017pmlb}, and the Delft yacht data \citep{gerritsma2013yacht} are included together with their SHA-256 checksums. The smooth-pipe data are read from the \texttt{fluids} package \citep{bell2016fluids}, and the melt-pool compilation \citep{akbari2022meltpoolnet} is downloaded from its public repository and verified against a recorded checksum, because it carries no redistribution license. The code and data will be deposited in an archival repository with a permanent identifier upon publication.

\bmhead{Code availability}
The complete synthetic-data generator, analysis code, generated metrics, and figure-production scripts are provided with the supplementary material. The package preserves the random seed, software requirements, and generated macros needed to reproduce every reported number and figure with three commands.

\bmhead{Author contributions}
\textbf{Mahmood Mousavi:} Conceptualization, Methodology, Software, Validation, Formal analysis, Investigation, Visualization, Writing -- original draft, Writing -- review \& editing. \textbf{Parisa Tayerani:} Formal analysis, Investigation, Visualization, Writing -- review \& editing. \textbf{Serena L. Green:} Formal analysis, Investigation, Visualization, Writing -- review \& editing.

\bmhead{Ethics approval and consent to participate}
Not applicable.

\begin{appendices}

\section{Architecture-to-demonstrator mapping}
\label{app:mapping}

\Cref{tab:implementationmapping} records which architectural components are executed by the reference implementation, which are executed only in restricted form, and which remain conceptual. The table is intended to prevent the reported results from being attributed to components that the code does not contain, and each row cites the evidence on which its status rests.

\begin{table}[H]
\centering
\caption{Implemented scope of the reproducible demonstrator}
\label{tab:implementationmapping}
\small
\begin{tabularx}{\textwidth}{@{}p{0.30\textwidth}p{0.19\textwidth}Y@{}}
\toprule
Architectural component & Present status & Evidence in this paper \\
\midrule
Typed expression grammar & Conceptual formulation & Type rules in \cref{subsec:grammar}; no expression-tree search in code \\
Unrestricted symbolic-structure posterior & Not implemented & Fixed polynomial libraries in the synthetic benchmarks; a three-member local library in the experimental study \\
Regime-boundary inference & Implemented & Breakpoint search in one dimension and linear normal-form search in two \\
Regime-number selection & Implemented & One or two regimes with a null control (\cref{tab:detection}); one to six regimes by exact segmentation (\cref{tab:nklaw}) \\
Coefficient estimation & Implemented & Least squares with a conditioning ridge term within each declared basis \\
Structural uncertainty & Not implemented generally & The fixed libraries do not span unrestricted symbolic alternatives \\
Parameter and boundary uncertainty & Partially implemented & Bootstrap refits and criterion-weighted boundary candidates \\
Covariate-support qualification & Implemented & Nearest-neighbor support and regime-confidence thresholds \\
Conformal predictive calibration & Implemented in distribution & Split-conformal residual intervals under exchangeable splits; coverage under pipe shift is measured but not corrected \\
Continuous-domain property verification & Not implemented & No symbolic or interval proof is executed \\
Finite-grid property checking & Implemented & Positivity and monotonicity on the two-dimensional out-of-domain grid \\
Safety-constrained design & Not implemented & The candidate interval is predeclared admissible \\
Disagreement-based acquisition & Implemented & Posterior-weighted predictive variance divided by cost; bootstrap-committee variance for pool-based acquisition \\
Committee adequacy check & Implemented & Residual chi-square test under a misspecified committee \\
Machine-readable Passport & Prototype schema and records & Schema in Appendix~\ref{app:schema}; records in Appendix~\ref{app:record}, with a JSON file for the experimental law \\
External baselines & Implemented & Operon, Bingo, and QLattice symbolic regression, sparse library regression, and Gaussian-process regression (\cref{tab:synthbaselines,tab:nkbench,tab:multibench}) \\
Experimental validation & Four datasets & Rough-pipe and smooth-pipe friction, yacht resistance, and melt-pool depth (\cref{subsec:resultsreal,subsec:resultsmulti}) \\
\bottomrule
\end{tabularx}
\end{table}

\section{Verification-status vocabulary}
\label{app:status}

\Cref{tab:status} defines the status values that a verification record may take, together with the evidential meaning that a reader is entitled to attach to each value. The values are ordered by evidential strength, and a record may be promoted to a stronger value only when a stronger method has been applied over the complete declared domain.

\begin{table}[H]
\centering
\caption{Evidence-specific status values for Equation Passport verification records}
\label{tab:status}
\small
\begin{tabularx}{\textwidth}{@{}p{0.27\textwidth}Y@{}}
\toprule
Status & Meaning \\
\midrule
\status{passed\_symbolically} & The property follows from exact symbolic manipulation under the declared assumptions. \\
\status{passed\_by\_interval} & Interval or branch-and-bound analysis establishes the property over the complete declared domain within tolerance. \\
\status{passed\_on\_grid} & No violation was found on the explicitly stored finite grid; no between-point guarantee is implied. \\
\status{failed} & At least one counterexample or solver failure has been identified and stored. \\
\status{inconclusive} & The selected verifier could neither establish nor refute the property. \\
\status{not\_checked} & No verification procedure has been run for the property. \\
\bottomrule
\end{tabularx}
\end{table}

\section{Equation Passport schema sketch}
\label{app:schema}

A production schema should be versioned and validated against a published specification, so that Passports produced by different tools or laboratories remain mutually interpretable. The following compact sketch illustrates the minimum structure, in which each top-level key corresponds to one field of \cref{tab:passport} or to the adequacy status introduced in \cref{subsec:resultsactive}.
\begin{lstlisting}[style=jsonstyle]
{
  "passport_version": "1.0.0",
  "equation": {
    "representation": "symbolic|fixed_basis|hybrid",
    "canonical_expression": "...",
    "regime_id": "...",
    "parameters": [...],
    "complexity": {...}
  },
  "types": {
    "input_units": {...},
    "output_units": "...",
    "tensor_roles": {...},
    "reference_frame": "..."
  },
  "assumptions": [...],
  "regime": {
    "gate": "...",
    "transition_surface": "...",
    "confidence": {...}
  },
  "validity_domain": {
    "representation": "polytope|intervals|classifier",
    "parameters": {...},
    "support_score": {...},
    "thresholds": {...},
    "boundary_uncertainty": {...}
  },
  "uncertainty": {
    "structural": {...},
    "regime": {...},
    "parametric": {...},
    "aleatoric": {...},
    "calibration": {...}
  },
  "verification": [
    {
      "property": "...",
      "domain": "...",
      "status": "passed_symbolically|passed_by_interval|passed_on_grid|failed|inconclusive|not_checked",
      "method": "...",
      "tolerance": 0.0,
      "evidence_location": "..."
    }
  ],
  "adequacy": {
    "statistic": "...",
    "reference_distribution": "...",
    "status": "adequate|flagged|not_checked"
  },
  "counterexamples": [...],
  "provenance": {
    "data_hashes": [...],
    "code_commit": "...",
    "environment": "...",
    "random_seed": 20260723,
    "timestamp": "..."
  },
  "next_experiment": {
    "controls": {...},
    "utility_definition": "...",
    "expected_utility": 0.0,
    "safety_status": "verified|predeclared_admissible|not_checked",
    "estimated_cost": 0.0,
    "stop_rule": "..."
  }
}
\end{lstlisting}

\section{Demonstrator Passport record}
\label{app:record}

\Cref{tab:demonstratorpassport} summarizes the evidence that can be attached to the two-dimensional reference result without exceeding what the code implements. Entries marked \status{not\_checked} identify the checks that a complete Passport would require and that the present demonstrator deliberately leaves open for subsequent implementation.

\begin{table}[H]
\centering
\caption{Compact Equation Passport record for the two-dimensional demonstrator on the reference dataset}
\label{tab:demonstratorpassport}
\small
\begin{tabularx}{\textwidth}{@{}p{0.28\textwidth}Y@{}}
\toprule
Field & Demonstrator value \\
\midrule
Representation & Two-regime fixed polynomial basis $[1,u,v,uv,u^2]$ \\
Training support & $[-0.86,0.86]^2$ \\
Evaluation domain & $[-1.18,1.18]^2$ \\
Boundary parameterization & $u\cos\theta+v\sin\theta-\rho=0$ \\
Estimated boundary & $\widehat\theta=22.19^{\circ}$ and $\widehat\rho=0.080$ \\
Out-of-domain RMSE & 0.0467 (median 0.0279 over 100 redraws) \\
Positivity and monotonicity & \status{passed\_on\_grid}; $V_{\OOD}=0.00\%$ on $15{,}600$ points \\
Support qualification & Regime confidence $\geq0.80$ and nearest-point distance $\leq0.100$ \\
Qualified share and error & 55.8\% of the grid; RMSE 0.0251 within the set and 0.0365 overall \\
Structural search status & Fixed basis; unrestricted symbolic search \status{not\_checked} \\
Continuous verification status & \status{not\_checked} \\
Safety status of active benchmark & Predeclared admissible interval; learned chance constraints \status{not\_checked} \\
Provenance & Root seed \texttt{20260723}; code and environment supplied with the reproducibility package \\
\bottomrule
\end{tabularx}
\end{table}

\Cref{tab:nkpassport} gives the corresponding record for the experimental pipe-friction law, which the reference implementation also writes as a JSON file that follows the schema of Appendix~\ref{app:schema}. The record contains a failed continuity check, because the independently fitted local laws differ at the breakpoints, and it reports the coverage obtained for unseen pipes beside the nominal result under exchangeability.

\begin{table}[H]
\centering
\caption{Compact Equation Passport record for the regime-aware law fitted to Nikuradse's pipe-friction measurements}
\label{tab:nkpassport}
\small
\begin{tabularx}{\textwidth}{@{}p{0.28\textwidth}Y@{}}
\toprule
Field & Recorded value \\
\midrule
Representation & Typed law \eqref{eq:multiregime} with four regimes in $\xi$ and the local laws of \cref{tab:nklaw} \\
Types & $\xi$ and $\eta$ are dimensionless groups; dimensional homogeneity \status{passed\_symbolically} \\
Training support & $-0.12\leq\xi\leq3.47$, $10^{3.63}\leq\Rey\leq10^{6.01}$, and $15\leq r/k\leq507$ \\
Breakpoints with 90\% intervals & $0.32$ $[0.26,0.64]$, $1.31$ $[1.17,1.37]$, and $2.41$ $[1.82,2.41]$ \\
Regime-count stability & Four regimes in 37.2\% and five in 46.6\% of 500 bootstrap refits \\
Held-out friction-factor error & 1.18\% for an unseen pipe and 0.49\% beyond the fitted range of $\xi$ \\
Qualified domain & 56.7\% of the sampled range; epistemic standard deviation at most 0.0174 \\
Calibration & 90\% split-conformal half-width 0.073; coverage 90.1\% under exchangeability and 85.5\% for an unseen pipe \\
Continuity at breakpoints & \status{failed}; discontinuities of up to 0.059 in $\eta$ stored as counterexamples \\
Positivity of the friction factor & \status{passed\_on\_grid} at the 362 observed conditions \\
Continuous verification status & \status{not\_checked} \\
Next experiment & Pool point of largest bootstrap-committee variance; predeclared admissible set \\
Provenance & Penn Machine Learning Benchmarks file \texttt{nikuradse\_1}, SHA-256 \texttt{be6942e1...}; root seed \texttt{20260723} \\
\bottomrule
\end{tabularx}
\end{table}

\end{appendices}

\bibliography{references}

\end{document}